\documentclass{ws-ijmpb}

\usepackage{amsmath,mathtools,braket}
\usepackage{bbm}
\usepackage[dvipsnames]{xcolor}
\usepackage{mathrsfs}
\newcounter{appref}

\begin{document}

\markboth{Kazuki Yamamoto and Ryusuke Hamazaki}
{Probing many-body dynamics through measurement records}

%
\catchline{}{}{}{}{}
%

\title{Probing monitored quantum many-body dynamics through measurement records} 

\author{KAZUKI YAMAMOTO$^*$}

\address{
Research Institute for Innovation and Co-Creation,
Osaka Metropolitan University, Sakai, Osaka 599-8531, Japan\\
Department of Physics, Osaka Metropolitan University,
Sumiyoshi, Osaka 558-8585, Japan\\
Nambu Yoichiro Institute of Theoretical and Experimental Physics (NITEP),
Osaka Metropolitan University, Sumiyoshi, Osaka 558-8585, Japan\\
$^*$Corresponding author: kazuki-yamamoto@omu.ac.jp}

\author{RYUSUKE HAMAZAKI}

\address{Nonequilibrium Quantum Statistical Mechanics RIKEN Hakubi Research Team, RIKEN Pioneering Research Institute (PRI), RIKEN Center for Interdisciplinary Theoretical and Mathematical
Sciences (iTHEMS), \\
Wako, Saitama 351-0198, Japan\\
ryusuke.hamazaki@riken.jp}

\maketitle

\begin{history}
\received{Day Month Year}
\revised{Day Month Year}
\end{history}

\begin{abstract}
We review the statistics of measurement records as probes of monitored quantum many-body systems.
In monitored open quantum systems, the measurement record itself carries information about the underlying many-body dynamics.
In particular, recording the detection times and corresponding jump channels without postselecting quantum states provides access to the statistical properties of measurement records, which can then be systematically analyzed using theoretical frameworks for open quantum systems.
We first introduce the basic framework of quantum trajectories and measurement records and summarize their relation to current fluctuations and large-deviation theory.
We then review representative studies demonstrating how the statistics of measurement records provide insights into nonequilibrium many-body dynamics, ranging from transport and phase transitions to spatiotemporal correlations.
We place particular emphasis on how measurement records from selected monitoring channels reveal spatiotemporal correlations through their fluctuations and waiting-time statistics, even when the unconditional steady state is featureless.
Finally, we discuss experimental prospects and open questions, including the universality of the statistical properties of measurement records in quantum many-body systems.
This topical review is intended as a guide to the statistics of measurement records as experimentally friendly, postselection-free diagnostics of monitored many-body dynamics.
\end{abstract}


\section{Introduction}
In monitored quantum many-body systems, conditioning on measurement records can reveal nontrivial physics, ranging from non-Hermitian phenomena in postselected no-jump dynamics\cite{Biella21,Gopalakrishnan21NH,Turkeshi21,LeGal23NH,Turkeshi23NH,Paviglianiti23,Malakar24} to measurement-induced phase transitions in the entanglement scaling of typical quantum trajectories.\cite{Fisher18,Yaodong19,Smith19,Skinner19,Cao19,Tang20,Fuji20,Goto20,Szyniszewski20,Lunt20,Alberton21,Jian21,Van21,Minato21,Muller21,Buchhold21,Turkeshi22,Piccitto22,Doggen22,Boorman22,Noel22,Koh22,Google23,Yamamoto23,Marcin23,Xing24,Poboiko24,Chahine24,Poboiko25,Matsubara25,Mochizuki25}
However, such quantities generally require postselection and can therefore be difficult to access experimentally, despite the efforts to evade the problem.\cite{Yamamoto23,Fisher23rev,Gullans20L,Ippoliti21,Grover21,Barratt22L1,Yaodong23,Mog23,Agrawal24,Ippoliti24,Akhtar24,Passarelli24,Altman24,Max24,Skinner25,Hansveer25,Kim25,Gong26}
In this review, we focus instead on the statistics of measurement records and the underlying many-body physics, exploiting the fact that these statistics can be constructed directly from the detection times and corresponding jump channels without postselecting quantum states.\cite{Carmichael89,Ueda90,Dalibard92,Wiseman93,Plenio98,Daley14,Garrahan18rev,Landi24}
Measurement records can be obtained experimentally through various schemes, including local particle loss,\cite{Ott13} fluorescence measurements,\cite{Kimble77} continuous monitoring of superconducting artificial atoms,\cite{Minev19} and mid-circuit measurements in quantum processors.\cite{Koh22}
In particular, mid-circuit measurements provide direct access to spatially and temporally resolved measurement records.\cite{Koh22}
Unlike conventional single-time observables, such records can encode correlations in both space and time.

In this review, we survey recent developments in using measurement records to investigate monitored many-body systems. 
Our main focus is on continuous monitoring, although we also discuss selected examples of monitored quantum circuits.
In particular, we focus on the following questions:
\begin{itemize}
    \item Can the statistics of measurement records remain nontrivial even when the steady state is a simple infinite-temperature state?
    \item How can the statistics of measurement records from selected monitoring channels reveal spatiotemporal correlations in many-body systems?
    \item How do existing frameworks such as current fluctuations and large deviations describe the spatiotemporal statistics of measurement records in many-body systems?
\end{itemize}
We note that we are not aiming at a comprehensive review of open quantum systems, for which a lot of excellent works are already available.\cite{Fisher23rev,Daley14,Landi24,Wiseman09,Muller12,Sieberer16,Ashida20,Weuner21,Harrington22,Landi22rev,Mori23,Albarelli24,Sieberer25,Fazio25,Hamazaki25rev}
While Refs.~\refcite{Fisher23rev,Daley14,Landi24,Wiseman09,Harrington22,Albarelli24,Fazio25,Hamazaki25rev} also discuss measurement records and quantum trajectories, the present review specifically focuses on the many-body physics encoded in the statistical properties of measurement records.

The statistics of measurement records that we introduce are important in several aspects. First, as mentioned above, they provide access to monitored quantum many-body dynamics without experimentally postselecting special quantum trajectories. Second, the statistics of measurement records can extract spatiotemporal correlations that are invisible in the steady-state density matrix. 
In open quantum systems, e.g., under particle-number measurement, the density matrix averaged over measurement outcomes often relaxes to a trivial infinite-temperature state,\cite{Poletti12} where nontrivial many-body structures are difficult to detect from local observables alone. However, the statistics of measurement records can retain information about measurement-induced correlations in the dynamics (cf. Sec.~\ref{sec_mbcurrent}). 
Third, the statistics of measurement records can exhibit many-body scaling and anomalous statistics beyond widely explored single-particle and few-body systems: in many-body systems, they can scale nontrivially reflecting spatial and temporal correlations induced by measurements and interactions (cf. Sec.~\ref{sec_subfluctuation} and Sec.~\ref{sec_wtd}). 
Fourth, the statistics of measurement records in many-body systems provide a bridge to the physics of current fluctuations and large-deviation theory.
In quantum transport and open quantum systems, current fluctuations, full counting statistics, and large-deviation theory have been developed as standard tools for studying nonequilibrium physics.
In the context of continuous measurement, quantum jumps naturally appear as measurement records, leading to quantum jump statistics; recent studies have unified these perspectives mainly in single-particle or few-body systems.\cite{Landi24} 
We connect this line of research to spatiotemporal measurement records in monitored quantum many-body systems and organize concepts of the statistics of measurement records.

The central message of this review is that measurement records are not merely measurement backaction or obstacles. 
In monitored many-body systems, the statistics of measurement records, such as fluctuations in the number of recorded events, spatiotemporal correlations, and waiting-time distributions, provide postselection-free probes of the underlying many-body dynamics, even when the unconditional steady state is featureless.
This review therefore aims to provide a unified perspective on the statistical properties of measurement records and their connection to quantum many-body physics, and to clarify open problems for future developments.
Although not discussed in detail in this review, learnability transitions represent a related line of research that investigates how the ability to infer properties of quantum systems from measurement records changes with the measurement strength.\cite{Barratt22L1,Agrawal24,Ippoliti24,Hansveer25,Kim25,Gong26}

The rest of this review is organized as follows. In Sec.~\ref{sec_basics}, we introduce the basics of quantum trajectories, focusing on quantum jump statistics. In Sec.~\ref{sec_current}, we introduce theoretical frameworks for current fluctuations, waiting-time distributions, and large-deviation statistics based on the ensemble-averaged dynamics. We then review recent progress in understanding many-body phenomena through the statistics of measurement records in Sec.~\ref{sec_mbcurrent}. 
In particular, in Sec.~\ref{sec_subfluctuation}, we will discuss anomalous many-body fluctuations of quantum jump statistics in a subsystem under continuous monitoring. Waiting-time distributions are the main topic of Sec.~\ref{sec_wtd}, where we see a unique behavior in a selected set of monitoring channels. 
Finally, in Sec.~\ref{sec_outlook}, we conclude the review and provide some outlooks for future studies. 

\section{Basic framework: monitored dynamics and quantum jump statistics}
\label{sec_basics}
In this section, we introduce the basic framework of quantum trajectories obtained by unraveling the Lindblad equation,\cite{Lindblad76,Gorini76} with particular emphasis on the statistics of quantum jumps.
For continuous-time monitoring, we assume that the unconditional dynamics are Markovian and described by a Lindblad equation.
In standard weak-coupling derivations, such a description is obtained under the Born--Markov and secular approximations.\cite{Breuer02}
The dynamics of individual quantum trajectories are governed by the It\^o-type stochastic master equation\cite{Dalibard92,Wiseman93,Wiseman09}
\begin{align}
d\rho_c
=
\mathscr L(\rho_c)dt
+
\sum_m
\left(
dN_m-\langle L_m^\dagger L_m\rangle_c dt
\right)
\left(
\frac{L_m\rho_c L_m^\dagger}
{\langle L_m^\dagger L_m\rangle_c}
-\rho_c
\right),
\label{eq_stochastic}
\end{align}
where $\rho_c$ denotes the conditional density matrix for a given quantum trajectory, $\langle O\rangle_c\equiv\mathrm{Tr}[O\rho_c]$, and $L_m$ is the Lindblad (jump) operator associated with channel $m$.
Here, $dN_m(t)=0,1$ counts a quantum jump in channel $m$, and the increments satisfy the relations for a marked point process\cite{Fuji20,Yamamoto23}
\begin{align}
dN_m(t)dN_n(t)=\delta_{mn}dN_m(t),
\quad
\mathbb E[dN_m(t)|\rho_c(t)]
=
\langle L_m^\dagger L_m\rangle_c dt.
\label{eq_mpp}
\end{align}
We remark that $\mathbb E[\cdots]$ describes the ensemble average over trajectory realizations.
The unconditional density matrix $\rho(t)=\mathbb E[\rho_c(t)]$ obeys the Lindblad equation
\begin{align}
\dot{\rho}
=\mathscr L(\rho)
&=-i[H,\rho]-\frac{1}{2}\sum_m
\left(
L_m^\dagger L_m\rho+\rho L_m^\dagger L_m-2L_m\rho L_m^\dagger
\right)\notag\\
&=-i(H_{\mathrm{eff}}\rho-\rho H_{\mathrm{eff}}^\dagger)
+\sum_m L_m\rho L_m^\dagger,
\label{eq_lindblad}
\end{align}
where we have introduced the non-Hermitian Hamiltonian
\begin{align}
H_\mathrm{eff}=H-\frac{i}{2}\sum_m L_m^\dagger L_m.
\label{eq_nhhamiltonian}
\end{align}
Throughout the following discussion of steady-state jump statistics, we take the initial density matrix to be the unconditional steady state,
\begin{align}
\rho_c(0)=\rho(0)=\rho_{\rm ss},
\quad
\mathscr L(\rho_{\rm ss})=0.
\end{align}
Thus, $\rho(t)=\rho_{\rm ss}$ holds for all times, although the conditional density matrix $\rho_c(t)$ evolves stochastically along individual trajectories.
In the case of local particle-number monitoring on a lattice, each jump channel corresponds to a lattice site $j$, and the jump operator is given by $L_j=\sqrt{\gamma}\,n_j$ with $n_j=c_j^\dagger c_j$ and measurement strength $\gamma$.
Since the jump operators are Hermitian and the total particle number is conserved, the infinite-temperature state\cite{Poletti12}
\begin{align}
\rho_{\rm ss}=\frac{\mathbbm{1}}{d_0},
\label{eq_sfqj_ss}
\end{align}
is a steady state within a fixed particle-number sector, where $\mathbbm{1}$ is the identity operator and $d_0$ is the Hilbert space dimension of that sector.

\begin{figure}[tb]
\centerline{\psfig{file=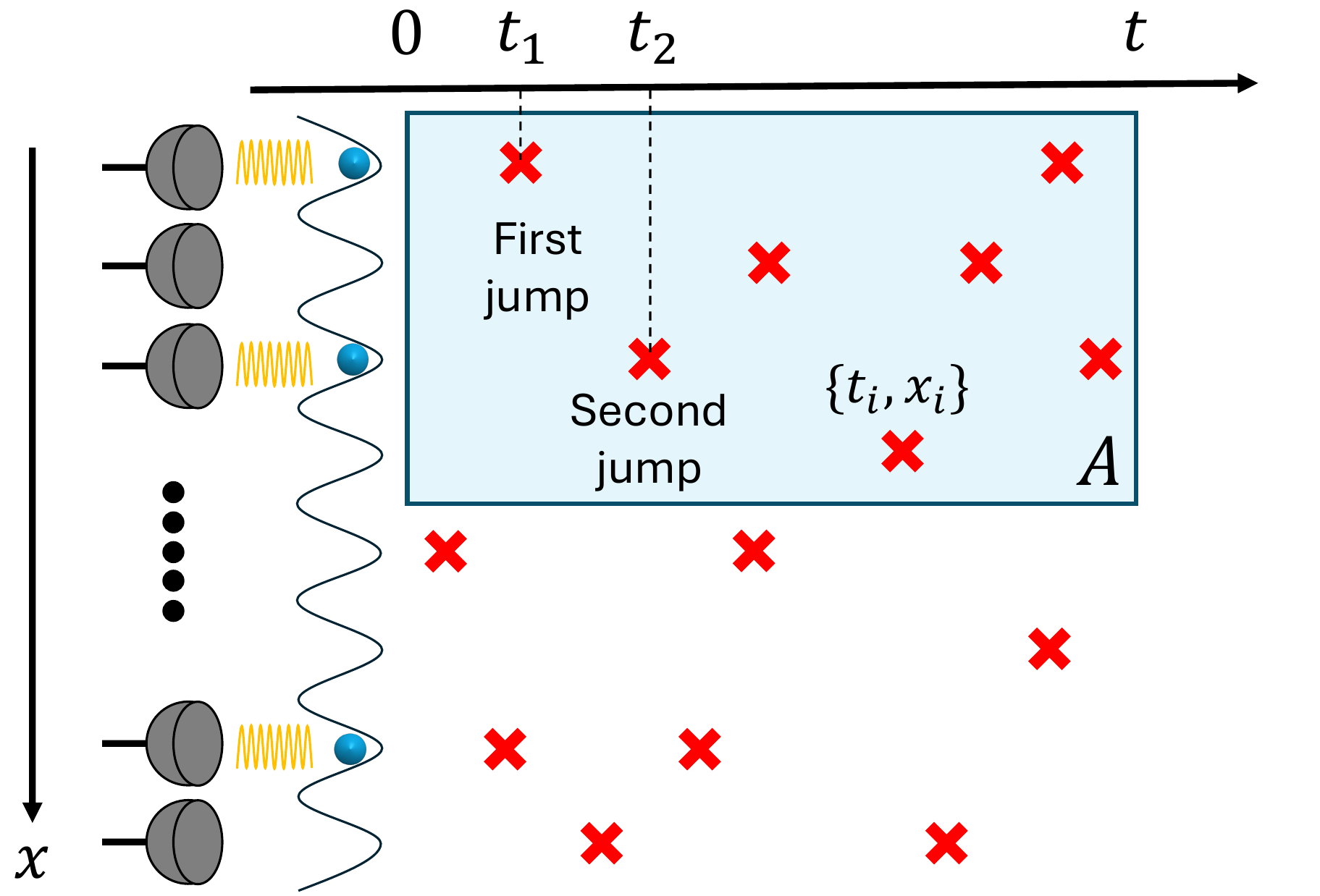,width=4in}}
\vspace*{8pt}
\caption{Schematic illustration for counting the number of jumps (red crosses) in the steady state of continuously monitored quantum many-body dynamics in the case of spatially resolved local monitoring.
The total number of jumps in the blue shaded region $A$ corresponds to Eq.~\eqref{eq_Njump} for $\nu_m=1$.
The probability distribution of $t_{12} \equiv t_2-t_1$ along trajectory realizations is identified as the waiting-time distribution.}
\label{fig_schematic}
\end{figure}

The central object here is not the postselected no-jump trajectory governed by the non-Hermitian Hamiltonian in Eq.~\eqref{eq_nhhamiltonian}, but the records of detected quantum jumps characterized by Eq.~\eqref{eq_stochastic}, from which dynamical observables can be constructed without postselecting quantum states.
More specifically, we denote the quantum jump record as $\{t_i,m_i\}$, where $t_i$ and $m_i$ denote the occurrence time and channel of the $i$-th quantum jump, respectively.
For spatially resolved local monitoring, the channel label $m_i$ identifies the position $x_i$ at which the jump occurs, as illustrated in Fig.~\ref{fig_schematic}.
Following the general framework of current statistics,\cite{Landi24} we define the weighted counting variable $N_A(t)$ for a selected set of jump channels $A$ as
\begin{align}
N_A(t)
=
\int_0^t
\sum_{m\in A}\nu_m dN_m(t^\prime),
\label{eq_Njump}
\end{align}
where $\nu_m$ is the weight assigned to a quantum jump in channel $m$.
For $\nu_m=1$ for all $m\in A$, $N_A(t)$ reduces to the total number of quantum jumps detected within $A$ up to time $t$.
For local particle-number monitoring, the set $A$ can correspond to a spatial subsystem, as illustrated in Fig.~\ref{fig_schematic}.
The mean
\begin{equation}
    \mathbb{E}[N_A(t)],
    \label{eq_mean}
\end{equation}
and variance
\begin{equation}
    V_A(t) = \mathbb E[N_A(t)^2]-\mathbb E[N_A(t)]^2,
    \label{eq_variance}
\end{equation}
are primary quantities to characterize fluctuations of the counting variable.
For the unweighted jump count with $\nu_m=1$, we further introduce the Fano factor\cite{Fano47}
\begin{equation}
    F_A(t)=\frac{V_A(t)}{\mathbb{E}[N_A(t)]}.
\end{equation}
We can then classify the counting fluctuations as
\begin{align}
    &\mathrm{Poissonian}:\quad F_A(t)=1,\\
    &\mathrm{super\text{-}Poissonian}:\quad F_A(t)>1,\\
    &\mathrm{sub\text{-}Poissonian}:\quad F_A(t)<1,
\end{align}
where super- (sub-) Poissonian statistics indicate that the quantum jumps are positively correlated (anticorrelated) on average.\cite{Mandel79,Zou90}

Moreover, we introduce the stochastic current as the rate of change of the counting variable,
\begin{align}
I_A(t)=\frac{dN_A(t)}{dt},
\end{align}
from which we can define the average current
\begin{align}
J_A\equiv\mathbb E[I_A(t)]
=
\frac{\mathbb E[dN_A(t)]}{dt}
=
\sum_{m\in A}\nu_m
\mathrm{Tr}[L_m^\dagger L_m\rho_{\rm ss}].
\label{eq_current}
\end{align}
Here, we have used Eq.~\eqref{eq_mpp} and $\mathbb E[\rho_c(t)]=\rho_{\rm ss}$ in the last equality.
Since the initial state is the steady state, $J_A$ is independent of time, and hence $\mathbb E[N_A(t)]=J_A t$.
The average current with $\nu_m=1$ is called the dynamical activity.\cite{Garrahan10}
Similarly, for the variance \eqref{eq_variance}, we define the following quantity:
\begin{align}
D_A(t)=\frac{dV_A(t)}{dt},
\label{eq_noise}
\end{align}
which we refer to as the noise throughout this review.\cite{Landi24,Blanter20}
This is because it quantifies the growth rate of the variance of the accumulated jump number, whose long-time limit, $D_A\equiv\lim_{t\to\infty}D_A(t)$, corresponds to the zero-frequency noise of the jump current.\cite{Landi24}
We note that this terminology is different from the stochastic noise entering fluctuating-hydrodynamic or Langevin equations.
As detailed below, the variance \eqref{eq_variance} and the noise \eqref{eq_noise} play important roles in characterizing many-body phenomena under continuous monitoring.

Finally, we consider the time interval $t_{12}\equiv t_2-t_1$ between the first and second quantum jumps in the selected set of channels $A$ after $t=0$ (see Fig.~\ref{fig_schematic} for the schematic illustration).
This quantity is called the waiting time, and its probability distribution over stochastic trajectories is denoted as the waiting-time distribution.\cite{Carmichael89,Vyas88,Reynaud88}

The quantities defined in this section are used to organize observables in measurement-induced dynamics that can be extracted solely from quantum jump records.
In the following section, we rewrite these physical observables using the ensemble-averaged dynamics, i.e., the Lindblad equation, which enables us to further evaluate the physics on the trajectory level.

\section{Quantum jump statistics through ensemble-averaged dynamics}
\label{sec_current}
\subsection{Variance and noise}
\label{sec_vn}
We should beware that, though quantum jump records and related physical quantities introduced in Sec.~\ref{sec_basics} are defined on the trajectory level, their statistical properties can be expressed through the ensemble-averaged dynamics governed by the Lindblad equation.\cite{Landi24}
To evaluate physical quantities using the Lindblad superoperator $\mathscr L$ given in Eq.~\eqref{eq_lindblad}, we focus on the fact that the variance \eqref{eq_variance} is rewritten through the two-point correlation function of the current fluctuation as
\begin{align}
V_A(t)
=
\int_0^t dt^\prime
\int_0^t dt^{\prime\prime}
F(t^\prime,t^{\prime\prime}),
\label{eq_variation_steady}
\end{align}
with
\begin{align}
F(t,t^\prime)
=
\mathbb E[I_A(t)I_A(t^\prime)]-J_A^2.
\label{eq_funvar}
\end{align}
We note that
\begin{align}
F(t,t^\prime)=F(t^\prime,t)
\end{align}
holds in general.
To proceed with the calculations, we compute the first term in Eq.~\eqref{eq_funvar} by replacing $t^\prime$ with $t+\tau$ and using the joint probability $P[dN_m(t)=1, dN_n(t+\tau)=1]$ ($\tau>0$), which denotes that quantum jumps occur in channels $m$ and $n$ at times $t$ and $t+\tau$, respectively, without any other restrictions in between.
We write
\begin{align}
\mathbb E[I_A(t)I_A(t+\tau)]
&=\frac{1}{dt^2}\sum_{m,n\in A}\nu_m\nu_n P[dN_m(t)=1,dN_n(t+\tau)=1]\notag\\
&=\frac{1}{dt^2}\sum_{m,n\in A}\nu_m\nu_n\mathbb E[P[dN_n(t+\tau)=1|dN_m(t)=1,\rho_c(t)]p_m^c(t)],
\label{eq_E_II}
\end{align}
where $P[\:\cdot\:|\:\cdot\:]$ stands for the conditional probability, $\rho_c(t)$ is the conditional density matrix before the jump at time $t$, satisfying $\mathbb E[\rho_c(t)]=\rho_{\rm ss}$, and we have introduced
\begin{align}
p_m^c(t)\equiv \mathrm{Tr}[\mathscr L_m\rho_c(t)]dt,
\end{align}
which represents the probability that a quantum jump occurs in channel $m$ at time $t$ for $\rho_c(t)$.
Here, $\mathscr L_m$ is the superoperator defined as
\begin{align}
\mathscr L_m(\rho)\equiv L_m\rho L_m^\dag.
\end{align}
Using the stochastic master equation \eqref{eq_stochastic}, we obtain the conditional density matrix immediately after a quantum jump in channel $m$ as
\begin{align}
\rho^\prime_c(t)\equiv\frac{\mathscr L_m\rho_c(t)}{\mathrm{Tr}[\mathscr L_m\rho_c(t)]}=\frac{\mathscr L_m\rho_c(t)dt}{p_m^c(t)}.
\label{eq_update_i}
\end{align}
With the use of the Lindblad equation \eqref{eq_lindblad}, we obtain the probability that a quantum jump takes place in channel $n$ at time $t+\tau$ for the time-evolved state $e^{\mathscr L\tau}\rho^\prime_c(t)$ as
\begin{align}
P[dN_n(t+\tau)=1|dN_m(t)=1,\rho_c(t)]
&=\mathrm{Tr}[\mathscr L_n e^{\mathscr L\tau}\rho^\prime_c(t)]dt\notag\\
&=\frac{(dt)^2}{p_m^c(t)}\mathrm{Tr}[\mathscr L_n e^{\mathscr L\tau}\mathscr L_m\rho_c(t)].
\label{eq_E_II2}
\end{align}
Then, Eq.~\eqref{eq_E_II} is evaluated by means of Eq.~\eqref{eq_E_II2} as
\begin{align}
\mathbb E[I_A(t)I_A(t+\tau)]
=
\mathrm{Tr}[\mathscr J_A e^{\mathscr L\tau}\mathscr J_A\rho_{\rm ss}],
\end{align}
with
\begin{align}
\mathscr J_A\rho=\sum_{m\in A}\nu_m L_m\rho L_m^\dag.
\label{eq_jump_superoperator}
\end{align}
For $\tau=0$, we separately evaluate the self-correlation contribution, obtaining
\begin{align}
\mathbb E[I_A(t)^2]
=
\frac{1}{(dt)^2}
\sum_{m\in A}\nu_m^2\mathbb E[dN_m(t)]
=
\frac{1}{dt}K_A,
\end{align}
where
\begin{align}
K_A\equiv
\sum_{m\in A}\nu_m^2
\mathrm{Tr}[L_m^\dagger L_m\rho_{\rm ss}].
\end{align}
$K_A$ reduces to the dynamical activity\cite{Garrahan07} when $\nu_m=\pm1$.
Thus, we arrive at
\begin{align}
F(t,t+\tau)
=
\delta(\tau)K_A
+
\mathrm{Tr}[\mathscr J_A e^{\mathscr L\tau}\mathscr J_A\rho_{\rm ss}]
-J_A^2,
\label{eq_fluctuation}
\end{align}
which gives the variance when substituted into Eq.~\eqref{eq_variation_steady}.
Since the current correlation function in Eq.~\eqref{eq_fluctuation} depends only on the time difference $\tau$, the noise defined in Eq.~\eqref{eq_noise} is given by
\begin{align}
D_A(t)
&=2\int_0^t dt^\prime F(t^\prime,t)\notag\\
&=2\int_0^t d\tau F(0,\tau)\notag\\
&=K_A+2\int_0^t d\tau
\left\{
\mathrm{Tr}[\mathscr J_A e^{\mathscr L\tau}\mathscr J_A\rho_{\rm ss}]
-J_A^2
\right\}.
\label{eq_noise_T_app}
\end{align}

\subsection{Waiting-time distribution}
Next, we write the waiting-time distribution in a manner similar to $F(t,t^\prime)$.\cite{Landi24,Yamamoto26}
In this case, we note that there should not be a quantum jump in the selected set of channels $A$ between the first and second ones in accessing the waiting-time distribution, while no such restrictions are required for calculating $F(t,t^\prime)$.
To describe the waiting time for quantum jumps occurring in the selected set of channels $A$, we introduce a modified superoperator $\mathscr L_0$,\cite{Brandes08} obtained by excluding jump terms associated with channels in $A$ from the full Liouvillian $\mathscr L$ as
\begin{align}
\mathscr L_0\equiv\mathscr L-\sum_{m\in A}\mathscr L_m.
\label{eq_nojump}
\end{align}
The set $A$ need not correspond to a spatial subsystem, as exemplified by direction-resolved photon detection.\cite{Clemens03}
The superoperator $\mathscr L_0$ describes the conditional evolution, which enforces the absence of quantum jumps in channels in $A$, while allowing jumps to occur in the complementary set of channels $\bar A$.
When $A$ includes all jump channels, $\mathscr L_0$ reduces to the no-jump generator governed by the non-Hermitian effective Hamiltonian \eqref{eq_nhhamiltonian}.

Using Eq.~\eqref{eq_nojump}, we calculate the waiting-time distribution starting from the initial state $\rho_{\rm ss}$.
The probability that the first quantum jump detected within $A$ occurs in channel $m$ after a time interval $t$ is given by
\begin{align}
p_{\mathrm{no},m}(t)
\equiv
\mathrm{Tr}[\mathscr L_m e^{\mathscr L_0t}\rho_{\rm ss}]dt.
\end{align}
The density matrix conditioned on the first quantum jump detected within $A$ occurring in channel $m$ at time $t$ is given by
\begin{align}
\rho^\prime_m(t)
\equiv
\frac{\mathscr L_m e^{\mathscr L_0t}\rho_{\rm ss}}
{\mathrm{Tr}[\mathscr L_m e^{\mathscr L_0t}\rho_{\rm ss}]}
=
\frac{\mathscr L_m e^{\mathscr L_0t}\rho_{\rm ss}dt}
{p_{\mathrm{no},m}(t)}.
\label{eq_update_i_wtd}
\end{align}
Note that the time evolution before the next quantum jump detected within $A$ is also generated by the superoperator $\mathscr L_0$.
Then, starting from $\rho^\prime_m(t)$, we obtain the probability that the next quantum jump detected within $A$ occurs in channel $n$ after an additional waiting time $\tau$ as
\begin{align}
P_0[dN_n(t+\tau)=1|dN_m(t)=1,\rho_{\rm ss}]
&\equiv
\mathrm{Tr}[\mathscr L_n e^{\mathscr L_0\tau}\rho^\prime_m(t)]d\tau
\notag\\
&=
\frac{
\mathrm{Tr}[\mathscr L_n e^{\mathscr L_0\tau}\mathscr L_m e^{\mathscr L_0t}\rho_{\rm ss}]
dt d\tau
}{
p_{\mathrm{no},m}(t)
}.
\label{eq_WTDcond}
\end{align}
where we have explicitly written the subscript $0$ for the conditional probability to emphasize that no quantum jumps are detected in channels in $A$ except for the two specified jump events.
Finally, the waiting-time distribution for the selected set of channels $A$, corresponding to the case where the first jump occurs in channel $m\in A$ after some elapsed time and the second jump occurs in channel $n\in A$ after a waiting time $\tau$, reads
\begin{align}
W(\tau,n;m)
&=
\int_0^\infty dt\,
\frac{p_{\mathrm{no},m}(t)}{dt}
\frac{P_0[dN_n(t+\tau)=1|dN_m(t)=1,\rho_{\rm ss}]}{d\tau}
\notag\\
&=
\int_0^\infty dt\,
\mathrm{Tr}[\mathscr L_n e^{\mathscr L_0\tau}\mathscr L_m e^{\mathscr L_0t}\rho_{\rm ss}].
\label{eq_WTDij}
\end{align}
Assuming that neither the first nor the second quantum jump among channels in $A$ is prevented by the presence of dark states, the waiting-time distribution satisfies the normalization condition\cite{Landi24,Yamamoto26}
\begin{align}
\sum_{m,n\in A}\int_0^\infty d\tau\,W(\tau,n;m)=1.
\label{eq_WTDnorm}
\end{align}

\subsection{Large-deviation statistics}
\label{sec_fcs}
Beyond the mean and variance of the counting variable $N_A(t)$ introduced in Sec.~\ref{sec_vn}, we now consider its entire probability distribution, with particular emphasis on its long-time behavior within large-deviation theory.\cite{Garrahan18rev,Landi24,Garrahan10}
We denote by $P_A(n,t)$ the probability that the counting variable $N_A(t)$ defined in Eq.~\eqref{eq_Njump} takes the value $n$ during a time interval $t$.
We introduce the moment-generating function
\begin{align}
Z_A(s,t)
&\equiv
\sum_{n\in\mathcal N} e^{sn}P_A(n,t)
=
\mathbb E\left[e^{sN_A(t)}\right],
\label{eq_fcs_generating}
\end{align}
where $\mathcal N$ denotes the set of possible values of $N_A(t)$ and $s$ is a real counting field.
While the characteristic function with $s=i\chi$ is commonly used in the literature on full counting statistics, here we adopt a real counting field $s$ to formulate the large-deviation statistics.

The generating function can be evaluated directly from a tilted Liouvillian.\cite{Landi24,Garrahan10,Carollo19}
To this end, we introduce the counting-field-dependent density matrix
\begin{align}
\rho_s(t)
\equiv
\mathbb E
\left[
e^{sN_A(t)}
\rho_c(t)
\right],
\label{eq_fcs_rhos}
\end{align}
which reduces to the unconditional density matrix at $s=0$.
Its time evolution is governed by
\begin{align}
\frac{d\rho_s(t)}{dt}
=
\mathscr L_s\bigl(\rho_s(t)\bigr),
\label{eq_fcs_tilted_evolution}
\end{align}
where the tilted Liouvillian is given by
\begin{align}
\mathscr L_s(\rho)
=
\mathscr L(\rho)
+
\sum_{m\in A}
\left(
e^{s\nu_m}-1
\right)
L_m\rho L_m^\dagger.
\label{eq_fcs_tilted}
\end{align}
Equivalently, the counting field modifies each counted jump term as
\begin{align}
L_m\rho L_m^\dagger
\longrightarrow
e^{s\nu_m}L_m\rho L_m^\dagger.
\end{align}
Thus, $\mathscr L_{s=0}=\mathscr L$, whereas for $s\neq0$ the tilted Liouvillian is generally not trace preserving.
The generating function is obtained simply by taking the trace as
\begin{align}
Z_A(s,t)
=
\mathrm{Tr}
\left[
e^{\mathscr L_s t}\rho_{\rm ss}
\right].
\label{eq_fcs_trace}
\end{align}

The importance of the tilted Liouvillian becomes particularly transparent in the long-time limit.
Assuming that the tilted Liouvillian $\mathscr L_s$ has a unique eigenvalue with the largest real part, the long-time behavior of Eq.~\eqref{eq_fcs_trace} is governed by this eigenvalue.
Denoting this by $\lambda_A(s)$, we obtain the scaled cumulant generating function
\begin{align}
\lambda_A(s)
&\equiv
\lim_{t\to\infty}
\frac{1}{t}
\log Z_A(s,t).
\label{eq_fcs_scgf}
\end{align}
Thus, the long-time statistics of the counting variable are encoded in the leading eigenvalue of the tilted Liouvillian as a function of the counting field $s$.\cite{Garrahan18rev,Garrahan10}
Note that, since $\mathscr L_{s=0}$ is the original trace-preserving Liouvillian, $\lambda_A(0)=0$.

For example, denoting cumulants by double brackets, the cumulants of $N_A(t)$ follow from derivatives of the generating function as
\begin{align}
\left\langle\!\left\langle
N_A(t)^r
\right\rangle\!\right\rangle
=
\left.
\frac{\partial^r}{\partial s^r}
\log Z_A(s,t)
\right|_{s=0}.
\end{align}
Consequently, their long-time growth rates are given by
\begin{align}
I_A^{(r)}
&\equiv
\lim_{t\to\infty}
\frac{1}{t}
\left\langle\!\left\langle
N_A(t)^r
\right\rangle\!\right\rangle
=
\left.
\frac{d^r\lambda_A(s)}{ds^r}
\right|_{s=0}.
\label{eq_fcs_cumulants}
\end{align}
In particular,
\begin{align}
I_A^{(1)}
&=
\left.
\frac{d\lambda_A(s)}{ds}
\right|_{s=0}
=
J_A,
\\
I_A^{(2)}
&=
\left.
\frac{d^2\lambda_A(s)}{ds^2}
\right|_{s=0}
=
D_A,
\label{eq_fcs_current_noise}
\end{align}
Thus, the average current $J_A$ and the zero-frequency noise $D_A$ correspond to the first two derivatives of the same scaled cumulant generating function at $s=0$, while higher derivatives give higher-order current cumulants.

The same framework naturally leads to a large-deviation description of quantum jump trajectories.\cite{Garrahan18rev,Garrahan10,Raphael15}
Here, we introduce the time-averaged current
\begin{align}
I=\frac{n}{t}.
\end{align}
Its probability distribution generally takes the asymptotic form
\begin{align}
P_A(n,t)
\asymp
e^{-t\Phi_A(I)}
\qquad
(t\to\infty),
\label{eq_fcs_large_deviation}
\end{align}
where $\Phi_A(I)$ is the large-deviation function.
The scaled cumulant generating function and the large-deviation function are related through the Legendre--Fenchel transformation
\begin{align}
\lambda_A(s)
&=
\sup_I
\left[
sI-\Phi_A(I)
\right],
\\
\Phi_A(I)
&=
\sup_s
\left[
sI-\lambda_A(s)
\right],
\label{eq_fcs_legendre}
\end{align}
where the second relation applies when the large-deviation function is convex.
In this sense, $\lambda_A(s)$ plays a role analogous to a dynamical free energy for the ensemble of quantum jump trajectories.\cite{Garrahan10}
Nonanalyticities of $\lambda_A(s)$ emerging in the thermodynamic limit can therefore signal dynamical phase transitions in trajectory space.

For transport problems, the weights $\nu_m$ can be chosen to distinguish jumps carrying current in opposite directions.
For example, assigning $\nu_m=+1$ and $-1$ to forward and backward transfer events multiplies the corresponding jump terms in the tilted Liouvillian by $e^{s}$ and $e^{-s}$, respectively.
This is the framework used below for the boundary-driven spin chains, where the scaled cumulant generating function determines the complete long-time current statistics and its successive derivatives yield the current cumulants.\cite{Znidaric14}
Recent developments in the theory of trajectory ensembles have extended the scope of large-deviation analysis in monitored quantum systems.
General ensemble relations between full counting statistics and first-passage-time statistics have been established for quantum Markovian processes,\cite{Menczel26} providing a direct connection between counting observables and temporal statistics of quantum jump records.
Li\cite{Li26} investigated trajectory ensembles biased by nonlinear functions of the conditional quantum state in monitored many-body systems and showed that, under certain conditions, such ensembles can be realized without postselection by introducing an auxiliary register to control the monitored dynamics.

\section{Many-body phenomena revealed by quantum jump statistics}
\label{sec_mbcurrent}
So far, we have introduced how quantum jump statistics reflect information of monitored systems through the superoperator for ensemble-averaged dynamics. 
While the statistics of stochastic trajectories have been extensively studied in classical\cite{Garrahan07,Garrahan17} and open quantum systems,\cite{Garrahan18rev,Raphael15} recent studies have revealed nontrivial features of quantum jump statistics arising from many-body effects, such as interactions and collective particle transport.
In this section, we provide an overview of such developments by exemplifying fundamental models, where we begin with large-deviation analysis of trajectory ensembles and then focus on dynamical phase transitions and spatiotemporal correlation of quantum jumps. 
In particular, we discuss these phenomena from a broader perspective that is not limited to continuous monitoring but also covers a wide range of monitoring schemes, including monitored quantum circuits.

\begin{figure}[tb]
\centerline{\psfig{file=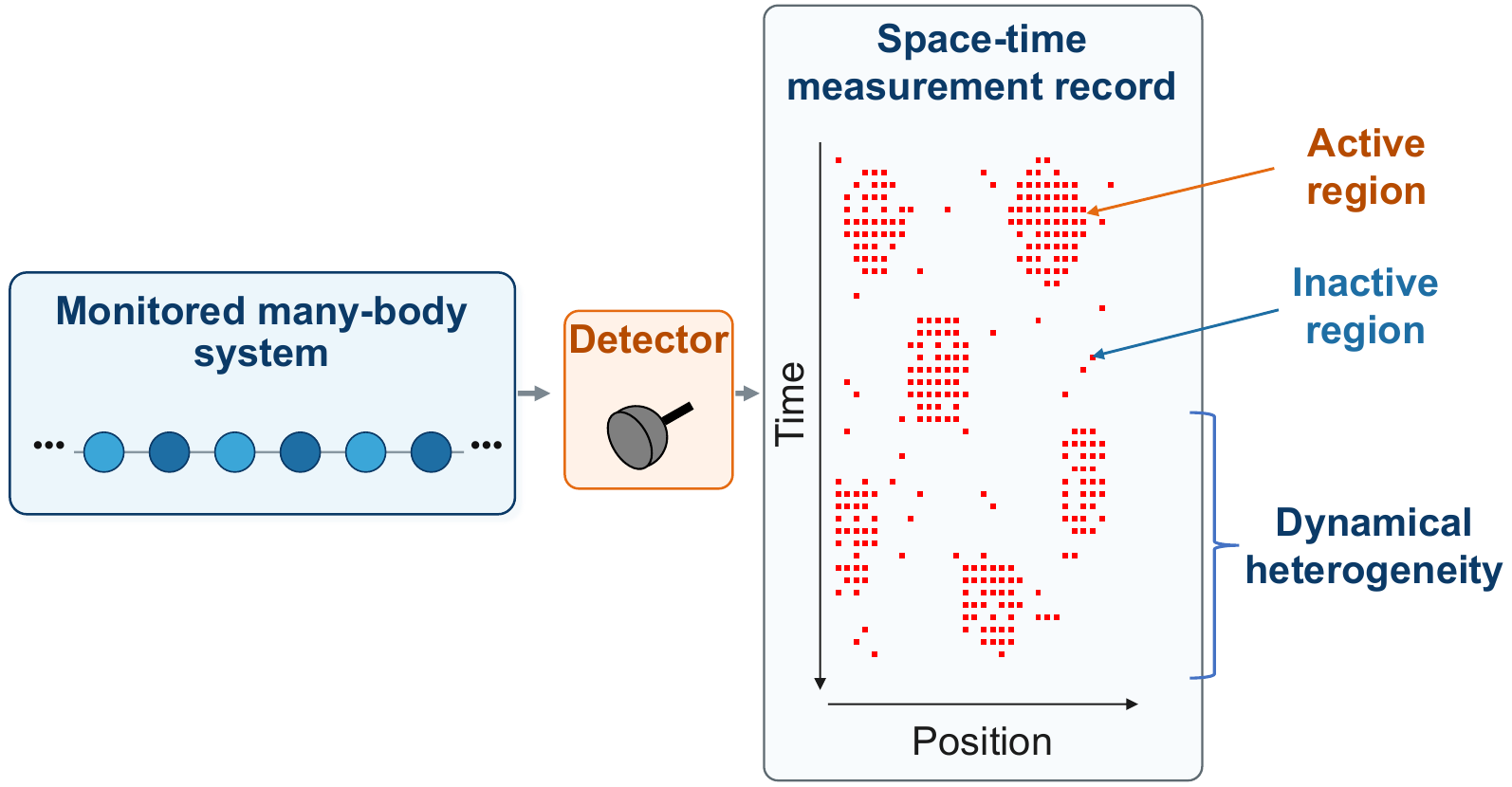,width=5in}}
\vspace*{8pt}
\caption{Schematic illustration of intermittency of emission events associated with quantum jumps. Densely and sparsely distributed jumps can coexist corresponding to active and inactive phases, respectively.}
\label{fig_intermittency}
\end{figure}

\subsection{Ising model}
A key starting point is the Ising model, which is one of the most fundamental many-body models studied in quantum trajectories.
To begin with, let us consider a transverse-field Ising model under an incoherent spin-flip\cite{Cenap12}:
\begin{gather}
H=h_x\sum_i S_i^x + J_z\sum_{\langle i,j \rangle}S_i^z S_j^z,\label{eq_Ising}\\
L_i=\sqrt \gamma S_i^-,\label{eq_flip}
\end{gather}
where $S_i^\alpha$ is the spin-$1/2$ operator, $\langle i,j \rangle$ denotes the sum over nearest-neighbor pairs, and $h_x$ and $J_z$ are the strengths of the transverse magnetic field and the interaction, respectively. Ates et al.\cite{Cenap12} studied a dissipative transverse-field Ising model from the viewpoint of the statistics of quantum jump trajectories. 
By using the dynamical activity as an order parameter, they identified a first-order dynamical phase transition between active and inactive trajectory phases.
Quantum trajectory simulations further revealed intermittent dynamics and bimodal activity distributions as $h_x/\gamma$ was varied, separating the inactive regime at small $h_x/\gamma$ from the active regime at large $h_x/\gamma$.
The coexistence of these phases appears as intermittency in the emission events associated with quantum jumps, namely as temporal switching between periods with many and few quantum jumps (see Fig.~\ref{fig_intermittency} for a schematic).
We note that the static order parameter, or the magnetization, is related to the dynamical activity, but not to the fluctuation, which should account for the temporal correlation.
In a subsequent paper, Lesanovsky et al.\cite{Lesanovski13} emphasized that, in such a dissipative quantum Ising model, the trajectory transition is accompanied by clear changes in ensemble-averaged stationary-state properties, whereas dissipative quantum glass models, inspired by classical kinetically constrained dynamics, demonstrate that trajectory-space dynamical behavior can remain nontrivial even when the ensemble-averaged stationary state is trivial.
Specifically, stronger kinetic constraints lead to long inactive periods and quantum jumps clustered in space and time, reflecting glassy dynamical heterogeneity.
Carollo et al.\cite{Carollo18A} addressed a complementary question: how rare quantum jump trajectories in a Markovian open quantum system can be made typical.
By applying the so-called quantum Doob transform, they showed that a biased ensemble of photon-emission trajectories can be realized as the typical dynamics of an alternative Markovian system. 
This construction was illustrated for a three-qubit version of Eqs.~\eqref{eq_Ising} and \eqref{eq_flip}.
It is also interesting that the Glauber--Ising chain, a classical version of the quantum Ising chain, can be analyzed through a biased generator that maps onto a non-Hermitian quantum spin chain.\cite{Hickey13}
This mapping reveals continuous trajectory phase transitions in the statistics of the time-integrated energy, in contrast to the first-order active--inactive transition discussed above.

\subsection{Boundary-driven spin chains}
\subsubsection{XX chain}
Another representative example is the boundary-driven XX chain, given by
\begin{align}
H =J\sum_{j}\left(S_j^x S_{j+1}^x+S_j^y S_{j+1}^y\right),
\label{eq_xx}
\end{align}
where the nonequilibrium driving is introduced through jump operators acting at the two edges as
\begin{align}
L_1=\sqrt{\gamma(1+\mu)}\,S_1^+,\quad
L_2=\sqrt{\gamma(1-\mu)}\,S_1^-,\label{eq_driveleft}
\end{align}
\begin{align}
L_3=\sqrt{\gamma(1-\mu)}\,S_L^+,\quad
L_4=\sqrt{\gamma(1+\mu)}\,S_L^-.\label{eq_driveright}
\end{align}
Here, the two boundary reservoirs impose different magnetizations $\pm \mu/2$ at the left and right edges, thereby generating a spin current through the chain.
For the boundary-driven XX model, \v{Z}nidari\v{c}\cite{Znidaric14} obtained the exact large-deviation statistics of the spin current in the thermodynamic limit.
The current statistics are obtained by weighting the right-boundary jump terms with a counting field. 
To be concrete, let $N_t$ be the net number of spin excitations, or the integrated current, transferred through the right boundary up to time $t$.
Using the large-deviation framework introduced in Sec.~\ref{sec_fcs}, we take the two jump channels at the right boundary as the counted channels.
With the convention that transfer from the system to the right reservoir is positive, the weights are chosen as $\nu_3=-1$ and $\nu_4=+1$ for the jump operators $L_3$ and $L_4$ in Eq.~\eqref{eq_driveright}, respectively.
The corresponding finite-time averaged current is $I^{(t)}=N_t/t$.
Its long-time statistics are characterized by the scaled cumulant generating function $\lambda(s)$ and the large-deviation function $\Phi(I)$ introduced in Sec.~\ref{sec_fcs}.
Likewise, the scaled current cumulants follow from Eq.~\eqref{eq_fcs_cumulants}, and we denote them here simply by $I_r$.

By introducing the dimensionless boundary coupling $\Gamma=2\gamma/J$ and $\epsilon=\Gamma+1/\Gamma$, \v{Z}nidari\v{c}\cite{Znidaric14} obtained the first few current cumulants exactly in the thermodynamic limit, without relying on a perturbative expansion in the boundary coupling.
In the dimensionless time units used in Ref.~\refcite{Znidaric14}, they are given by
\begin{align}
I_1 &= \frac{2\mu}{\epsilon},\\
I_2 &= \frac{\epsilon^2-3\mu^2}{\epsilon^3},\\
I_3 &= \frac{\mu}{2\epsilon^5}
\left[
\epsilon^2(\epsilon^2-9)-3\mu^2(\epsilon^2-10)
\right].
\end{align}
These expressions show that the current statistics depend on the boundary coupling only through $\epsilon$. 
The exact large-deviation function gives the full current distribution and exhibits phase-transition-like singularities in the thermodynamic limit.
The large-deviation function, evaluated numerically from the exact characteristic polynomial, exhibits discontinuous jumps to infinity at the upper and lower bounds of the time-averaged current in the thermodynamic limit, signaling phase-transition-like behavior.

This line of work was further extended to the boundary-driven XX chain with bulk dephasing,\cite{Znidaric14E} given by
\begin{align}
L_{j}^{\mathrm{deph}}=\sqrt{\gamma}\,S_j^z,
\end{align}
in addition to Eqs.~\eqref{eq_xx}-\eqref{eq_driveright}.
The main difference from the dephasing-free case discussed above is the nature of transport: the boundary-driven XX chain without dephasing is ballistic, whereas bulk dephasing makes the transport diffusive.\cite{Znidaric10}
Accordingly, the latter connects current fluctuations to hydrodynamic descriptions such as the additivity principle and macroscopic fluctuation theory.

\subsubsection{XXZ chain}
Interestingly, interactions can enrich the physics, as highlighted in the boundary-driven XXZ chain 
\begin{align}
H =J\sum_{j}\left(S_j^x S_{j+1}^x +S_j^y S_{j+1}^y \right)
+J_z\sum_j S_j^z S_{j+1}^z,
\label{eq_xxz}
\end{align}
where the jump terms are given in Eqs.~\eqref{eq_driveleft} and \eqref{eq_driveright}. 
Bu\v{c}a and Prosen\cite{Buca14} studied the long-time statistics of spin currents in the weakly boundary-driven XXZ chain using the tilted Liouvillian formalism.
To leading order in the system--bath coupling, the current cumulants are independent of the XXZ anisotropy $J_z/J$ and depend only on the boundary coupling strength and the driving parameter $\mu$.
They further derived third-order corrections in the system--bath coupling for the boundary-driven XXZ chain, which explicitly depend on the anisotropy and the system size.
For the boundary-driven XXZ chain with the jump operators defined in Eqs.~\eqref{eq_driveleft} and \eqref{eq_driveright}, \v{Z}nidari\v{c}\cite{Znidaric14B} numerically evaluated the first four spin-current cumulants in the nonequilibrium steady state in the gapped regime $J_z/J>1$, without relying on a perturbative expansion in the system--bath coupling.
Unlike the boundary-driven XX chain with dephasing discussed above, this model contains no bulk dephasing, and its diffusive spin transport arises from the interaction in the XXZ Hamiltonian \eqref{eq_xxz}.
However, although the first two cumulants scale as $1/L$ in a diffusive manner, the third and fourth cumulants do not, indicating that current fluctuations contain information beyond that encoded in the average current.

\subsection{Two-photon-driven Kerr resonator}
The two-photon-driven Kerr resonator, or parametrically pumped Kerr model, describes a single nonlinear cavity mode with Kerr interaction and coherent two-photon driving.\cite{Bartolo16,Puri17} 
In a rotating frame, the Hamiltonian is written as
\begin{align}
H
=
-\Delta a^\dagger a
+\frac{U}{2}a^{\dagger 2}a^2
+\frac{G}{2}\left(a^{\dagger 2}+a^2\right),
\end{align}
where $\Delta$ is the detuning, $U$ characterizes the Kerr nonlinearity, and $G$ is the amplitude of the coherent two-photon parametric pump.
Here, $a$ ($a^\dag$) is the annihilation (creation) operator of the cavity photon mode.
As is typical for a lossy cavity, photons leak out of the cavity via continuous measurement. 
This single-photon loss channel is described by the jump operator
\begin{align}
L=\sqrt{\kappa}\,a .
\end{align}

Kewming et al.\cite{Landi22} investigated the fluctuations of the measurement current in this model near nonequilibrium phase transitions.
Although the model consists of a single bosonic mode, the weak-nonlinearity limit $U/\kappa\to0$ plays the role of the thermodynamic limit, with $\kappa/U$ serving as an effective system size.
In this limit, the photon occupation in the high-occupation phase scales as $\kappa/U$, and the model exhibits both continuous and discontinuous dissipative phase transitions as the detuning $\Delta$ or the two-photon driving strength $G$ is varied.\cite{Bartolo16,Beaulieu25}
For finite $U/\kappa$, these transitions are rounded into smooth crossovers.
The authors considered two different continuous-measurement schemes corresponding to different unravelings of the same Lindblad dynamics: direct photodetection, which yields a discrete quantum jump record, and homodyne detection, which measures a quadrature of the emitted field by mixing it with a reference field, yielding a continuous measurement record with Gaussian white noise.
Although the measurement currents differ between the two schemes, the zero-frequency noise is defined in both cases as the long-time growth rate of the variance of the integrated measurement current.
Comparing the scaling of the noise between the two schemes thus reveals how signatures of dissipative phase transitions depend on the choice of measurement scheme.
At the discontinuous transition, the zero-frequency noise $D$ diverges exponentially with $\kappa/U$ for both detection schemes, reflecting the exponentially increasing lifetimes of the metastable states, which give rise to long-lived current correlations.
Near the continuous transition, however, the scaling of the noise depends strongly on the measurement scheme: the photodetection noise exhibits an algebraic divergence with $\kappa/U$, whereas the homodyne noise exhibits an exponential divergence.
This contrasting behavior arises because homodyne detection along an appropriate quadrature can resolve switching between two symmetry-related metastable states, whereas direct photodetection cannot distinguish these states because they have the same photon occupation.

More recently, Matsumoto et al.\cite{Matsumoto25} investigated the dynamical structure of output-current fluctuations in the same driven-dissipative Kerr model.
Rather than focusing only on the noise $D$, they analyzed the time-dependent current autocorrelation function and its characteristic timescale near the dissipative phase transition.
Around the continuous transition, they found that the current correlations evolve from overdamped relaxation to a short-time oscillatory behavior as the driving strength $G$ is increased.
The characteristic correlation time develops a pronounced peak near the transition point, reflecting the critical slowing down expected from the closing of the Liouvillian gap.\cite{Minganti18}
At finite detuning, they also investigated the discontinuous transition, where the current correlations exhibit slow relaxation near the transition.
They further applied the same analysis to the dissipative XYZ model, where the crossover between overdamped and oscillatory current correlations provides a particularly clear signature of the dissipative phase transition and allows the critical point to be accurately estimated.

\subsection{Space--time correlations in monitored many-body systems}
\subsubsection{Monitored collision models with kinetic constraints}
In parallel with the continuous-time Lindblad dynamics discussed above, Cech et al.\cite{Cech25} considered a discrete-time collision model of a monitored many-body system.
Collision models describe open quantum dynamics through repeated interactions between the system and ancillary degrees of freedom representing the environment.\cite{Rau63,Ciccarello22}
By measuring the ancillary degrees of freedom after each interaction, one obtains a discrete-time measurement record associated with the conditional dynamics of the system.\cite{CavesMilburn87,Brun02}
At each time step, a chain of system qubits is coupled to an ancillary chain through
\begin{align}
H_{\rm CM}
=
H_{\rm S}\otimes\mathbbm{1}
+
\sqrt{\frac{g}{\Delta t}}
\sum_{i=1}^{L}P_i\otimes T_i^x ,
\end{align}
where $P_i=1-n_i$ is the projector onto the ground state of the $i$th system qubit, $n_i$ is the projector onto its excited state, $T_i^x$ is the spin-$1/2$ operator acting on the corresponding ancillary qubit, and $g$ characterizes the system--ancilla coupling.
The system Hamiltonian is given by
\begin{align}
H_{\rm S}
=
\Omega\sum_{i=1}^{L}S_i^x
+
V\sum_{i=1}^{L}n_i n_{i+1},
\end{align}
where $\Omega$ is the Rabi frequency, and $V$ is the strength of the nearest-neighbor interaction.
After each collision of duration $\Delta t$, the ancillary qubits are measured in the computational basis and reset to their initial state.
The resulting binary outcomes $k_i(t)=0,1$ form a space--time measurement record associated with each quantum trajectory.
The authors analyzed the space--time correlations of the measurement outcomes, which are defined as
\begin{align}
c_{\bm{\delta}}(t)
=
\frac{1}{L}\sum_{i=1}^{L}
\left\{
\mathbb{E}[k_i(t-\delta_t)k_{i+\delta_i}(t)]
-
\mathbb{E}[k_i(t-\delta_t)]
\,\mathbb{E}[k_{i+\delta_i}(t)]
\right\},
\end{align}
where $\bm{\delta}=(\delta_i,\delta_t)$ denotes the spatial and temporal separation.
Using these correlations together with large-deviation analysis, they investigated the strong-interaction regime, where the Rydberg-blockade mechanism gives rise to kinetically constrained dynamics.
Remarkably, although the ensemble-averaged stationary state is a featureless infinite-temperature state, individual trajectories exhibit heterogeneous dynamics with coexisting fast and slow regions in space and time.
These features are directly visible in the ancillary measurement records: fast regions are associated with frequent $k_i(t)=1$ outcomes, whereas such outcomes are suppressed in slow regions.
The resulting spatiotemporal patterns resemble the intermittent dynamics schematically illustrated in Fig.~\ref{fig_intermittency}.

As a subsequent development, Cech et al.\cite{Cech26} extended this approach to large-scale space--time measurement records using tensor-network simulations.
Focusing on the same monitored collision model, they observed large inactive space--time clusters composed of $k_i(t)=0$ outcomes, embedded within active regions characterized by frequent $k_i(t)=1$ outcomes.
To characterize these regions, they introduced the dynamical free energy
\begin{align}
F_{\ell\times\tau}
=
-\log p_{\ell\times\tau},
\end{align}
where $p_{\ell\times\tau}$ is the probability of observing an inactive space--time region with spatial size $\ell$ and temporal duration $\tau$.
They found that the dynamical free energy exhibits a crossover from area-dominated to boundary-dominated scaling for intermediate cluster sizes, reminiscent of the hydrophobic effect near a liquid--vapor transition.
For sufficiently large temporal sizes, the area-dominated behavior reappears.
They also found an effective attraction between inactive regions, which favors their clustering.
Importantly, the slow temporal correlations associated with the coexistence of active and inactive dynamics remain visible even in the presence of readout errors and disordered interactions.
These results demonstrate that many-body dynamics hidden in the ensemble-averaged stationary state can be revealed directly from space--time measurement records.

Going beyond the analysis of structures appearing in individual space--time measurement records, Cea et al.\cite{Cea26} developed a tensor-network framework to directly investigate the full ensemble of quantum trajectories within large-deviation theory.
Instead of sampling individual trajectories, their method accesses the dominant eigenvalue and eigenvector of the tilted quantum channel, from which the scaled cumulant generating function and the trajectory-space phase diagram can be obtained.
Their framework also provides access to quantum many-body states conditioned on the measurement records, revealing that inactive regions in the records are associated with long-lived local excitations in the system.
We note, however, that experimentally accessing such conditioned quantum states generally requires postselection corresponding to particular measurement outcomes, in contrast to observables constructed directly from the measurement records themselves.

\subsubsection{Monitored East circuit models}
In a related direction, Cech et al.\cite{Cech26b} investigated monitored East circuit models, in which, unlike the collision model discussed above, the kinetic constraint is directly incorporated into quantum gates that condition the evolution of each qubit on the state of its preceding neighboring qubit.
The unitary evolution is followed by local ancilla-assisted measurements with tunable measurement strength at each time step.
For projective measurements, quantum coherences are removed after each time step, reducing the dynamics to a classical stochastic Floquet-East model.
Reducing the measurement strength allows quantum coherences to persist, continuously connecting the classical stochastic dynamics to genuinely quantum monitored dynamics.
By interpreting space--time measurement records as configurations of an effective $(1+1)$-dimensional statistical system, they characterized the coexistence of active and inactive dynamical phases.
They proved the existence of the corresponding dynamical phase transition in the classical limit and numerically showed that signatures of this coexistence persist as the measurement strength is reduced into the quantum regime.
Very recently, this perspective was experimentally implemented on the IBM superconducting quantum processor \texttt{ibm\_kingston}.
Cech et al.\cite{Cech27} realized a Floquet-East model and obtained spatially and temporally resolved trajectories through mid-circuit measurements of ancillary qubits.
Although the intrinsic hardware noise effectively softens the kinetic constraint, they observed pronounced dynamical heterogeneity in the measurement records.
They further found that the probability of inactive space--time regions exhibits a crossover from area- to boundary-dominated scaling, providing an experimental signature of glassy many-body dynamics at the trajectory level.

\subsubsection{Continuous-time measurement records}
In contrast to the discrete-time monitored dynamics discussed above, recent studies have explored space--time measurement records in continuously monitored quantum many-body systems.
Salatino et al.\cite{Salatino26} investigated a long-range dissipative spin system exhibiting a steady-state dissipative phase transition between paramagnetic and ferromagnetic phases. They showed that spatial and temporal correlations of quantum jump detection events provide clear signatures of the underlying phases.
They further analyzed the full counting statistics and waiting-time distributions of the quantum jumps, demonstrating that trajectory-resolved observables capture dynamical information beyond conventional steady-state quantities.
Fitzner et al.\cite{Fitzner26} considered the quantum contact process, a kinetically constrained many-body model in which the creation of activity is facilitated by neighboring active sites while active sites can spontaneously decay, leading to an absorbing-state phase transition between inactive and active phases.
Focusing on continuous heterodyne monitoring, they applied an unsupervised machine-learning method based on an autoencoder to extract characteristic patterns from noisy space--time measurement records.
They showed that the two phases and the transition between them can be identified directly from the measurement records without specifying an order parameter a priori.

A complementary use of continuous-time quantum jump trajectories is to resolve how individual measurement events shape the entanglement dynamics.
This perspective highlights the broader significance of studying quantum jumps, beyond the statistics of measurement records themselves, for understanding how measurement backaction shapes entanglement dynamics in individual quantum trajectories.
From this perspective, Le Gal et al.\cite{Le24} investigated how stochastic quantum jumps modify measurement-induced entanglement dynamics beyond the no-click limit governed by the non-Hermitian Hamiltonian.
They introduced the statistics of gain and loss of entanglement entropy associated with quantum jumps and with the non-Hermitian evolution between successive jumps, respectively, and constructed a classical stochastic random-walk model with partial resetting that captures the resulting entanglement dynamics.
For the monitored Su--Schrieffer--Heeger chain, the weak-monitoring regime of the no-click dynamics exhibits volume-law entanglement, whereas the inclusion of quantum jumps strongly suppresses the entanglement growth, leading to a steady-state logarithmic entanglement scaling.
By contrast, in the weak-monitoring phase of the transverse-field Ising chain, the effect of quantum jumps is much weaker, and the logarithmic entanglement scaling already present in the no-click dynamics remains essentially unchanged.
They further examined the applicability of this gain--loss picture to an interacting $U(1)$-symmetric fermion chain,
\begin{align}
H
=
-\sum_{j=1}^{L}
\left(
c_j^\dagger c_{j+1}
+\mathrm{H.c.}
\right)
+
V\sum_{j=1}^{L}
(1-2n_j)(1-2n_{j+1}),
\end{align}
under local particle-number monitoring,
\begin{align}
L_j=\sqrt{2\gamma}\,n_j .
\end{align}
For $V\neq0$, interactions change the weak-monitoring behavior of the full quantum jump dynamics from the logarithmic entanglement scaling found in the noninteracting $U(1)$-symmetric case to a volume law.
Despite this qualitative change in the entanglement scaling, the same gain--loss description and effective random-walk model continue to capture the entanglement dynamics in the interacting system.
Within this framework, they found that the probability that a quantum jump causes a substantial change in the entanglement decreases as the state becomes more highly entangled, in contrast to the noninteracting case.
The resulting suppression of jump-induced entanglement loss at large entanglement provides a possible mechanism for stabilizing the volume-law phase at weak monitoring.
We note that the logarithmic scaling found for the $U(1)$-symmetric noninteracting models, including the monitored SSH chain, is a finite-size behavior and is expected to eventually cross over to an area law in the thermodynamic limit, implying the absence of a genuine measurement-induced entanglement transition.\cite{Cao19,Poboiko23,Fava24,Starchl25,Niederegger26,Fan26,Yin26,Liao26,KloiberTollinger26}

\section{Anomalous fluctuations of quantum jumps in subsystems of monitored many-body systems}
\label{sec_subfluctuation}

\subsection{Anomalous measurement-induced crossover in quantum jump statistics}
Having discussed representative many-body phenomena encoded in measurement records, we now focus on fluctuations of quantum jumps, with particular attention to those in a subsystem.
For local particle-number monitoring, particle-number conservation fixes the total rate of quantum jumps as shown below, making fluctuations of quantum jumps in the whole system essentially trivial.
In a subsystem, by contrast, the particle number within the subsystem is not generally conserved, and the corresponding jump statistics can retain nontrivial spatiotemporal correlations.
In Ref.~\refcite{Yamamoto25}, a measurement-induced crossover in the subsystem fluctuations of quantum jumps was identified, from Poissonian scaling in the weak-measurement regime to anomalous super-Poissonian scaling in the strong-measurement regime.

As a representative model, we consider a one-dimensional chain of hard-core bosons\cite{Paredes04,Kinoshita04} with periodic boundary conditions, given by
\begin{align}
H
=
\frac{J}{2}\sum_{j=1}^{L}
\left(
b_{j+1}^{\dagger}b_j+b_j^{\dagger}b_{j+1}
\right)
+
J_z\sum_{j=1}^{L}n_j n_{j+1},
\label{eq_sfqj_H}
\end{align}
where $b_j$ is the annihilation operator of hard-core bosons satisfying $b_j^2=0$ and $n_j=b_j^\dagger b_j$.
This model is equivalent to the XXZ spin chain with anisotropy $J_z/J$.
The local particle number is continuously monitored through the jump operators
\begin{align}
L_j=\sqrt{\gamma}\,n_j ,
\label{eq_sfqj_jump}
\end{align}
as introduced in Sec.~\ref{sec_basics}.
Throughout this subsection, we set all weights in Eq.~\eqref{eq_Njump} to unity ($\nu_j=1$), so that $N_A(t)$ counts the total number of quantum jumps within $A$.
Since each jump channel corresponds to a lattice site in this model, the set of channels $A$ introduced in Sec.~\ref{sec_basics} can be identified with a spatial subsystem.
For notational simplicity, when $A$ is replaced by $1$, $L/2$, or $L$, the corresponding quantities refer to the sets of sites $\{1\}$, $\{1,\ldots,L/2\}$, or $\{1,\ldots,L\}$, respectively.

We focus primarily on the half-filled sector and take the initial density matrix to be the infinite-temperature state in Eq.~\eqref{eq_sfqj_ss}.
Thus, the unconditional stationary state itself is independent of the measurement strength, even though the statistics of the measurement records strongly depend on $\gamma$ as discussed below.
We first consider the number of quantum jumps detected in a half-chain subsystem,
\begin{align}
N_{L/2}(t)
=
\int_0^t
\sum_{j=1}^{L/2}dN_j(t^\prime),
\label{eq_sfqj_Nhalf}
\end{align}
whose variance is denoted by $V_{L/2}(t)$.
At half filling, its average is
\begin{align}
\mathbb{E}[N_{L/2}(t)]
=
\frac{\gamma Lt}{4}.
\label{eq_sfqj_meanhalf}
\end{align}
For comparison, the corresponding quantity for the whole system satisfies
\begin{align}
\mathbb{E}[N_L(t)]
=
\frac{\gamma Lt}{2}.
\end{align}
Importantly, particle-number conservation fixes the total jump rate along every trajectory as
\begin{align}
\sum_{j=1}^{L}
\langle L_j^\dagger L_j\rangle_c
=
\gamma
\left\langle
\sum_{j=1}^{L}n_j
\right\rangle_c
=
\frac{\gamma L}{2}.
\label{eq_sfqj_totalrate}
\end{align}
Consequently, quantum jumps in the whole system follow Poissonian statistics with a constant jump rate $\gamma L/2$, for which the variance equals the mean,
\begin{align}
V_L(t)
=
\mathbb{E}[N_L(t)]
=
\frac{\gamma Lt}{2},
\label{eq_sfqj_total}
\end{align}
irrespective of the measurement strength.
However, the subsystem fluctuation $V_{L/2}(t)$ behaves quite differently.

\begin{figure}[tb]
\centerline{\psfig{file=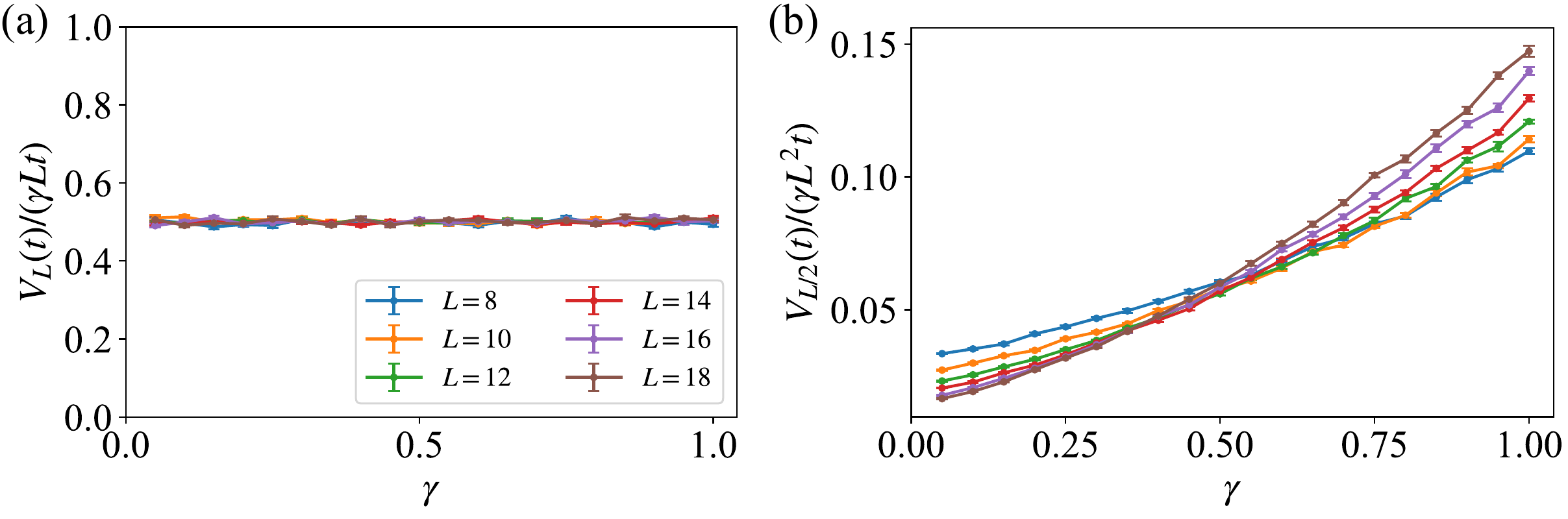,width=5in}}
\vspace*{8pt}
\caption{
Numerical results for fluctuations of quantum jumps in the Heisenberg model ($J_z/J=1$), obtained from 832 quantum trajectories with a counting time of $t=990$.
(a) Rescaled variance for the whole system, $V_L(t)/(\gamma Lt)$, and (b) rescaled variance for the half-chain subsystem, $V_{L/2}(t)/(\gamma L^2t)$, plotted as functions of the measurement strength $\gamma$ for system sizes $L=8,10,\ldots,18$.
The variance for the whole system obeys Poissonian statistics, whereas that for the half-chain subsystem exhibits a measurement-induced crossover in its system-size scaling. 
In the figure, $V_{L/2}$ increases slower and faster than $\sim L^2$ for small and large $\gamma$, respectively.
The numerical results are averaged over 20 consecutive time intervals of length $990$ after an initial relaxation time of $200$.
}
\label{fig_sfqj_variance}
\end{figure}

Figure~\ref{fig_sfqj_variance} shows the numerical results reported in Ref.~\refcite{Yamamoto25} for the continuously monitored Heisenberg model with $J_z/J=1$ in the long-time regime.
While $V_L(t)$ exhibits the trivial Poissonian scaling $V_L(t)\simeq\gamma L t /2$ independently of the measurement strengths in Fig.~\ref{fig_sfqj_variance}(a), $V_{L/2}(t)$ depends nonlinearly on both $\gamma$ and $L$ in Fig.~\ref{fig_sfqj_variance}(b).
In particular, Fig.~\ref{fig_sfqj_variance}(b) reveals a crossover in the system-size scaling of $V_{L/2}(t)$ as the measurement strength $\gamma$ is increased.
The origin of this measurement-induced crossover can be understood using the relation between the noise and current fluctuations derived in Sec.~\ref{sec_current}.

For the half-chain subsystem, the jump superoperator defined in Eq.~\eqref{eq_jump_superoperator} becomes
\begin{align}
\mathscr J_{L/2}\rho
=
\gamma\sum_{j=1}^{L/2}n_j\rho n_j ,
\end{align}
and the dynamical activity satisfies
\begin{align}
K_{L/2}
=
J_{L/2}
=
\frac{\gamma L}{4}.
\end{align}
Equation~\eqref{eq_noise_T_app} therefore reduces to
\begin{align}
D_{L/2}(t)
=
\frac{\gamma L}{4}
+
2\gamma^2
\int_0^t d\tau
\sum_{i,j=1}^{L/2}
\left\langle
n_i^\prime(\tau)n_j^\prime
\right\rangle_{\rm ss},
\label{eq_sfqj_noise}
\end{align}
where
\begin{align}
n_j^\prime
\equiv
n_j-\langle n_j\rangle_{\rm ss},
\qquad
n_j^\prime(\tau)
=
e^{\mathscr L^\dagger\tau}n_j^\prime .
\end{align}
Here, $\langle\cdots\rangle_{\rm ss}$ denotes the expectation value with respect to $\rho_{\rm ss}$, and $\mathscr L^\dagger$ is the adjoint Liouvillian generating the time evolution in the Heisenberg picture.
It is convenient to introduce the integrated autocorrelation function for the half-chain subsystem as
\begin{align}
C_{L/2}^{\rm int}(t)
\equiv
\int_0^t d\tau
\sum_{i,j=1}^{L/2}
\left\langle
n_i^\prime(\tau)n_j^\prime
\right\rangle_{\rm ss}.
\label{eq_sfqj_Cint}
\end{align}
Equation~\eqref{eq_sfqj_noise} is then written as
\begin{align}
D_{L/2}(t)
=
\frac{\gamma L}{4}
+
2\gamma^2 C_{L/2}^{\rm int}(t).
\end{align}

For sufficiently long times, the noise approaches a constant value, since the integrated autocorrelation function becomes constant.\cite{Landi24}
In this regime, the variance of the half-chain subsystem can be evaluated as
\begin{align}
V_{L/2}(t)
&\simeq
\frac{\gamma Lt}{4}
+
2\gamma^2 t\,
C_{L/2}^{\rm int},
\label{eq_sfqj_decomp}
\end{align}
where we have omitted the $t$ dependence of $C_{L/2}^{\rm int}(t)$. 
The first contribution,
\begin{align}
V_{L/2}^{\rm act}(t)
\equiv
\frac{\gamma Lt}{4},
\end{align}
originates from the dynamical activity and obeys the conventional volume-law scaling.
The second contribution,
\begin{align}
V_{L/2}^{\rm anom}(t)
\equiv
2\gamma^2t\,
C_{L/2}^{\rm int},
\end{align}
stems from integrated spatiotemporal correlations of local particle-number fluctuations within the monitored subsystem and is responsible for the anomalous super-Poissonian enhancement.
While the contribution from the dynamical activity increases linearly with $\gamma$, the anomalous contribution grows more rapidly with $\gamma$ because of both the explicit factor $\gamma^2$ and the enhancement of $C_{L/2}^{\rm int}$ with increasing measurement strength.
The competition between these two contributions gives rise to the measurement-induced crossover in the system-size scaling of the subsystem fluctuations.
In contrast, for the whole system, particle-number conservation gives
\begin{align}
\sum_{i,j=1}^{L}
\left\langle
n_i^\prime(\tau)n_j^\prime
\right\rangle_{\rm ss}
=
\left\langle
\left(
\sum_{i=1}^{L}n_i^\prime(\tau)
\right)
\left(
\sum_{j=1}^{L}n_j^\prime
\right)
\right\rangle_{\rm ss}
=0,
\end{align}
which indicates that the anomalous contribution vanishes for the whole system, consistently with the Poissonian statistics in Eq.~\eqref{eq_sfqj_total}.

\begin{figure}[tb]
\centerline{\psfig{file=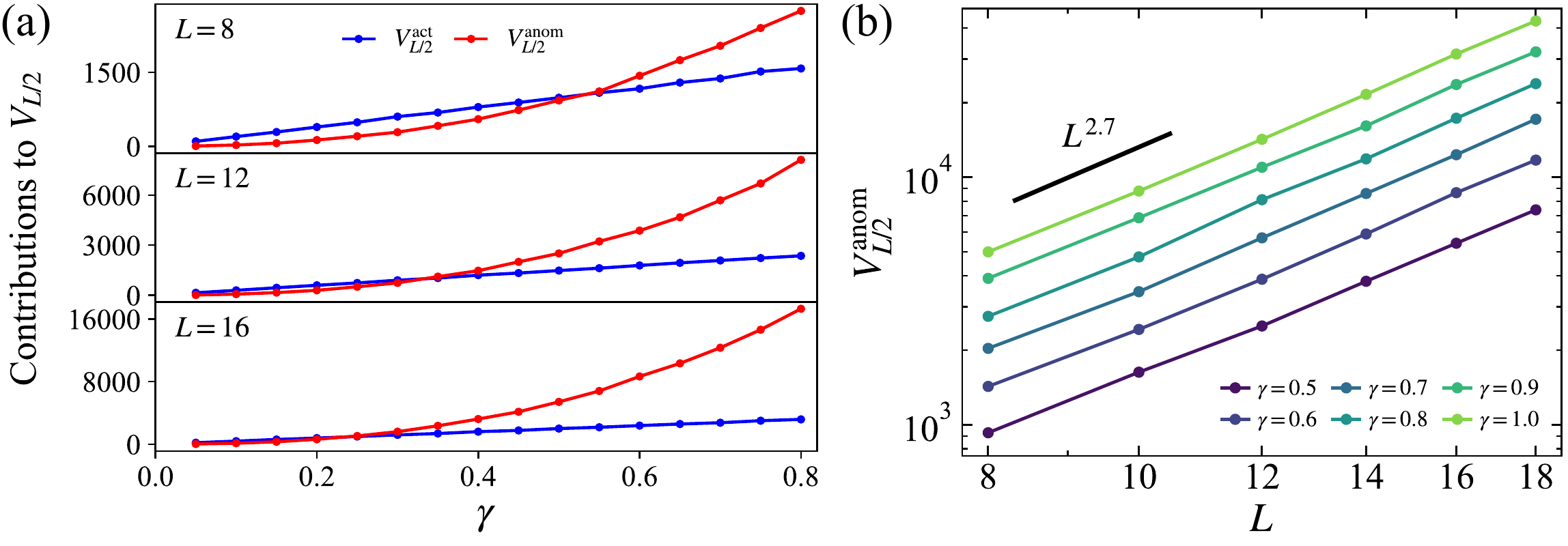,width=5in}}
\vspace*{8pt}
\caption{
Numerical results for $V_{L/2}^{\rm act}$ and the anomalous contribution $V_{L/2}^{\rm anom}$ in the Heisenberg model ($J_z/J=1$).
(a) The dominant contribution to $V_{L/2}$ changes from $V_{L/2}^{\rm act}$ to $V_{L/2}^{\rm anom}$ as the measurement strength $\gamma$ is increased for each system size $L=8$ (top), $12$ (middle), and $16$ (bottom).
(b) System-size dependence of $V_{L/2}^{\rm anom}$ for measurement strengths $\gamma=0.5,0.6,\ldots,1.0$, exhibiting anomalous super-Poissonian scaling.
The black solid line indicates the power-law scaling $L^{2.7}$ as a guide to the eye.
The simulation parameters and numerical methods are the same as in Fig.~\ref{fig_sfqj_variance}.
}
\label{fig_sfqj_anomalous}
\end{figure}

Figure~\ref{fig_sfqj_anomalous}(a) shows the decomposition of the half-chain fluctuation into the dynamical activity and the anomalous contribution.\cite{Yamamoto25}
In the weak-measurement regime, $V_{L/2}^{\rm act}$ characterized by the Poissonian statistics is dominant for the system sizes considered.
On the other hand, as the measurement strength is increased, $V_{L/2}^{\rm anom}$ becomes dominant and exhibits the super-Poissonian scaling
\begin{align}
V_{L/2}^{\rm anom}
\propto
L^\alpha .
\label{eq_sfqj_scaling}
\end{align}
For the Heisenberg model ($J_z/J=1$) shown in Fig.~\ref{fig_sfqj_anomalous}(b), the finite-size scaling analysis for $L=8,10,\ldots,18$ at $\gamma=1$ gives $\alpha=2.67\pm0.02$.
Including the results for other interaction strengths, the values $\alpha=2.64\pm0.02$, $2.66\pm0.02$, $2.67\pm0.02$, and $2.67\pm0.02$ are obtained for $J_z/J=0$, $0.5$, $1$, and $1.5$, respectively.
Furthermore, extending the finite-size scaling analysis up to $L=20$, Ref.~\refcite{Yamamoto26} reported $\alpha=2.65\pm0.02$, $2.69\pm0.02$, $2.68\pm0.02$, and $2.66\pm0.02$ for the same interaction strengths, respectively.
Thus, similar values of $\alpha\simeq2.7$ are consistently obtained over a broad range of interaction strengths.
The same anomalous scaling is also observed at different fillings and in nonintegrable models preserving the global $U(1)$ symmetry.\cite{Yamamoto25}
These observations strongly suggest that the anomalous subsystem fluctuation reflects a universal property of continuously monitored many-body systems rather than a model-specific feature.
We emphasize that the measurement-induced crossover discussed here is distinct from the measurement-induced entanglement transition.
The former originates from a change in the dominant contribution to the subsystem fluctuations of quantum jumps from $V_{L/2}^\mathrm{act}$ to $V_{L/2}^\mathrm{anom}$, whereas the latter involves a sharp change in the entanglement scaling of quantum trajectories in the thermodynamic limit.
Physically, such an enhancement of the fluctuation can be regarded as the Zeno effect;\cite{Itano90} if a quantum jump occurs in a subsystem, the next jump tends to occur in the same subsystem.
As discussed in the next subsection, this perspective is further supported by an exact analysis of free fermions, where the dynamic scaling and its associated exponents can be determined analytically.

\subsection{Dynamic scaling and universality of quantum jump statistics}
\label{sec_exact_dynamic_scaling}
The numerical results discussed in the preceding subsection suggest that the anomalous system-size scaling of subsystem fluctuations of quantum jumps is robust against changes in the interaction strength and other microscopic details.
However, these results are based on finite-size numerical simulations in the long-time regime.
This motivates us to investigate whether the universality of quantum jump statistics can be established analytically and whether it extends beyond the long-time regime to encompass the temporal evolution of the fluctuations.
To address this question, we focus on dynamic scaling, which has played a central role in characterizing nonequilibrium universality in both classical systems\cite{KPZ86,Wakita97,Myllys01,Planet07,Takeuchi10,Takeuchi18} and quantum many-body systems.\cite{Sieberer25,Erne18,Prufer18,Fujimoto20,Fujimoto21,Glidden21,Fujimoto22,Huh24,Gazo25,Kwon26}
Here, we review the analytical results established in Ref.~\refcite{Yamamoto26e}, which demonstrated that the subsystem noise and variance of quantum jumps exhibit dynamic scaling with universal scaling exponents and scaling functions for continuously monitored free fermions at arbitrary measurement strengths and for interacting fermions in the strong-measurement limit.
Throughout this subsection, we explicitly indicate the dependence on the total system size $L$ in quantities such as $D_M^{\rm anom}(L,t)$ and $V_M^{\rm anom}(L,t)$, where $M$ denotes the number of consecutive sites in the subsystem.

\subsubsection{Exact solution for continuously monitored free fermions}
We first consider a one-dimensional free-fermion chain under continuous monitoring of the local particle number, described by the Hamiltonian
\begin{align}
H=-J\sum_{j=1}^{L}
\left(
c_{j+1}^\dagger c_j+c_j^\dagger c_{j+1}
\right),
\label{eq_dynamic_Hfree}
\end{align}
where $c_j$ is the fermionic annihilation operator at site $j$.
We impose periodic boundary conditions and consider the half-filling sector with even $L$.
Throughout this subsection, we set $J=1$.
The jump operators are given by $L_j=\sqrt{\gamma}n_j$ with $n_j=c_j^\dagger c_j$, as in the preceding subsection.

Using the translational invariance of the stationary state and the Liouvillian, the anomalous contribution to the subsystem noise can be expressed as
\begin{align}
D_M^{\rm anom}(L,t)
=
2\gamma^2
\int_0^t d\tau
\sum_{j,k=1}^{M}C_L(j-k,\tau),
\label{eq_dynamic_noise_C}
\end{align}
where we have introduced the spatiotemporal correlation function
\begin{align}
C_L(x,t)
\equiv
\left\langle n_{x+1}^\prime(t)n_1^\prime\right\rangle_{\rm ss}.
\label{eq_dynamic_C}
\end{align}
Thus, the calculation of the subsystem noise reduces to that of the spatiotemporal correlation function under the ensemble-averaged Lindblad dynamics.

For free fermions, this correlation function can be calculated exactly by exploiting the closed equation of motion for fermionic bilinear operators.
To this end, we introduce the matrix element
\begin{align}
F_{x_1,x_2}(t)
\equiv
\mathrm{Tr}\left[
c_{x_1+1}^\dagger c_{x_2+1}
e^{\mathscr L t}(n_1\rho_{\rm ss})
\right]
-\frac{1}{4}\delta_{x_1,x_2},
\label{eq_dynamic_F}
\end{align}
where $x_1,x_2\in\mathbb Z/L\mathbb Z$.
The correlation function in Eq.~\eqref{eq_dynamic_C} is obtained from the diagonal component as
\begin{align}
C_L(x,t)=F_{x,x}(t).
\label{eq_dynamic_CF}
\end{align}
A direct calculation using the Lindblad equation yields the closed equation of motion
\begin{align}
i\frac{d}{dt}F_{x_1,x_2}(t)
=&F_{x_1+1,x_2}(t)+F_{x_1-1,x_2}(t)
-F_{x_1,x_2+1}(t)-F_{x_1,x_2-1}(t)\notag\\
&+i\gamma(\delta_{x_1,x_2}-1)F_{x_1,x_2}(t),
\label{eq_dynamic_F_evo}
\end{align}
with the initial condition
\begin{align}
F_{x_1,x_2}(0)
=
\frac{\delta_{x_1,x_2}(L\delta_{x_1,0}-1)}
{4(L-1)}.
\label{eq_dynamic_F_ini}
\end{align}
The closure of Eq.~\eqref{eq_dynamic_F_evo} allows us to calculate the spatiotemporal correlation function without solving the full many-body Lindblad equation.
By exploiting translational invariance, the initial-value problem given by Eqs.~\eqref{eq_dynamic_F_evo} and \eqref{eq_dynamic_F_ini} can be decomposed into independent momentum sectors.
Reference~\refcite{Yamamoto26e} obtained the exact finite-size solution of the anomalous contribution to the noise as
\begin{align}
D_M^{\rm anom}(L,t)
=
&\frac{\gamma^2}{2(L-1)}
\sum_{m=1}^{L-1}
\frac{\sin^2(Mm\pi/L)}{\sin^2(m\pi/L)}
\int_0^t d\tau\,e^{-\gamma\tau}\notag\\
&\times\oint_{\Gamma_m}\frac{du}{2\pi i}
e^{-i\kappa_m\tau u}
\frac{\kappa_m U_{L-1}(u)}
{\kappa_m[T_L(u)-\sigma_m]-i\gamma U_{L-1}(u)},
\label{eq_dynamic_noise_exact}
\end{align}
where $T_n(u)$ and $U_n(u)$ are the Chebyshev polynomials of the first and second kinds, respectively, and $\Gamma_m$ is a positively oriented contour enclosing all poles of the integrand.
Here, $\kappa_m\equiv4\sin(m\pi/L)$ and $\sigma_m\equiv(-1)^{m+L/2}$.
Equation~\eqref{eq_dynamic_noise_exact} holds for arbitrary subsystem sizes $M$ and measurement strengths $\gamma>0$.

\begin{figure}[tb]
\centerline{\psfig{file=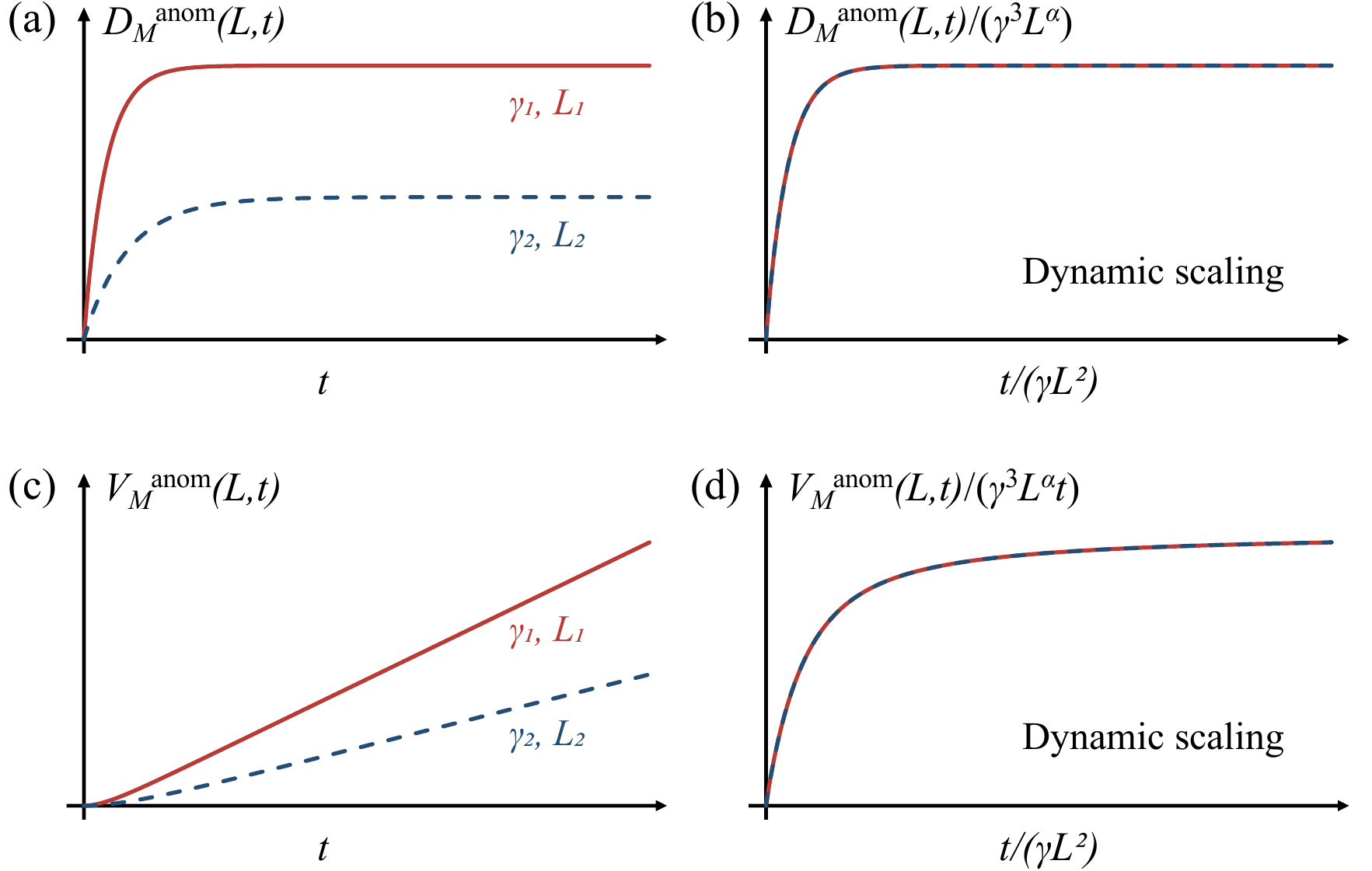,width=5in}}
\vspace*{8pt}
\caption{
Schematic illustration of the dynamic scaling of subsystem fluctuations of quantum jumps.
(a) Time evolution of the anomalous contribution to the noise $D_M^{\rm anom}(L,t)$ for different system sizes and measurement strengths.
(b) Scaling collapse of the noise according to Eq.~\eqref{eq_dynamic_scaling_general}.
(c) Time evolution of the anomalous contribution to the variance $V_M^{\rm anom}(L,t)$ for the same parameters as in (a).
(d) Scaling collapse of the variance according to Eq.~\eqref{eq_dynamic_variance}.
}
\label{fig_dynamic_schematic}
\end{figure}

\subsubsection{Universal scaling exponents and scaling functions}
The exact solution in Eq.~\eqref{eq_dynamic_noise_exact} allows us to analytically establish the dynamic scaling of the subsystem noise, i.e., time evolution of the subsystem noise exhibits the scaling collapse due to the spatiotemporal scaling (see Fig.~\ref{fig_dynamic_schematic}).
In the scaling limit $L,t\to\infty$ with fixed $\gamma>0$ and $t/(\gamma L^2)$, the anomalous contribution to the noise takes the form
\begin{align}
D_M^{\rm anom}(L,t)
\simeq
\gamma^3L^\alpha
f_M\left(\frac{t}{\gamma L^z}\right).
\label{eq_dynamic_scaling_general}
\end{align}
Here the dynamic exponent is $z=2$, and the system-size scaling exponent reads $\alpha=1$ and $\alpha=3$ for a single site and half chain, respectively.
Introducing the scaling variable $\xi\equiv t/(\gamma L^2)$, we obtain the corresponding scaling functions as
\begin{align}
f_1(\xi)
&=
\sum_{m=1}^{\infty}
\frac{1-e^{-8m^2\pi^2\xi}}
{8m^2\pi^2},
\label{eq_dynamic_fsingle}\\
f_{\rm half}(\xi)
&=
\sum_{m=1}^{\infty}
\frac{1-e^{-8(2m-1)^2\pi^2\xi}}
{8(2m-1)^4\pi^4},
\label{eq_dynamic_fhalf}
\end{align}
where $f_{L/2}\equiv f_{\rm half}$.
As schematically illustrated in Figs.~\ref{fig_dynamic_schematic}(a) and \ref{fig_dynamic_schematic}(b), the rescaled noise collapses onto a universal scaling function independent of the measurement strength.
For $\xi\ll1$, the scaling functions grow as power laws of the rescaled time $\xi$, namely, $f_1(\xi)\propto\sqrt{\xi}$ and $f_{\rm half}(\xi)\propto\xi$, whereas for $\xi\gg1$, they approach constant values of $1/48$ and $1/768$, respectively.
\footnote{A termwise expansion of Eq.~\eqref{eq_dynamic_fsingle} in $\xi$ gives a divergent linear coefficient.
The correct scaling $f_1(\xi)\propto\sqrt{\xi}$ is obtained by replacing the sum with an integral (see Ref.~\refcite{Yamamoto26e}).}
While the finite-size scaling analysis in the preceding subsection yielded an effective exponent of $\alpha\simeq2.7$ even for noninteracting systems, the present exact result establishes that the asymptotic exponent for the half-chain noise is $\alpha=3$ in the thermodynamic limit for free fermions.

The variance of subsystem quantum jumps also exhibits dynamic scaling, as schematically illustrated in Figs.~\ref{fig_dynamic_schematic}(c) and \ref{fig_dynamic_schematic}(d).
Integrating Eq.~\eqref{eq_dynamic_scaling_general} over time, we obtain
\begin{align}
V_M^{\rm anom}(L,t)
&\simeq
\gamma^3L^\alpha t
F_M\left(\frac{t}{\gamma L^2}\right),
\label{eq_dynamic_variance}\\
F_M(\xi)
&\equiv
\frac{1}{\xi}
\int_0^\xi d\zeta\,f_M(\zeta).
\label{eq_dynamic_Fscaling}
\end{align}
Since the dynamical activity becomes subleading in the scaling limit, the total noise and variance exhibit the same dynamic scaling as their anomalous contributions.
The asymptotic scaling behavior of the noise and variance obtained from Eqs.~\eqref{eq_dynamic_scaling_general} and \eqref{eq_dynamic_variance} in the regimes $\xi\ll1$ and $\xi\gg1$ is summarized in Table~\ref{tab_dynamic_asymptotic}.
Thus, the anomalous fluctuations of subsystem quantum jumps are characterized by universal scaling in both space and time.

Importantly, the dynamic exponent $z=2$ reflects the diffusive nature of the dynamics, consistent with the $L^{-2}$ scaling of the Liouvillian gap.\cite{Cai13,Znidaric15}
We note, however, that the Liouvillian gap alone does not generally characterize the entire relaxation dynamics of open quantum systems.\cite{Mori23gap,Shirai24}
In contrast to $z$, the exponent $\alpha$ reflects not only the relaxation time scale but also the system-size dependence of the spatiotemporal correlation function $C_L(x,t)$ and its spatial summation over the subsystem.
Consequently, $\alpha$ depends on how the subsystem size $M$ scales with the total system size $L$, since the spatial summation in Eq.~\eqref{eq_dynamic_noise_C} involves only the local autocorrelation for a single site, whereas it includes correlations between different sites as well for a half chain.

\begin{table}[tb]
\tbl{
Asymptotic scaling of subsystem fluctuations of quantum jumps in the regimes $\xi\ll1$ and $\xi\gg1$, where $\xi=t/(\gamma L^2)$.
Numerical prefactors are omitted.
}{
\begin{tabular*}{0.9\textwidth}{@{\extracolsep{\fill}}lccc@{}}
\toprule
Subsystem & Quantity & \multicolumn{2}{c}{Scaling regime}\\
\cline{3-4}
& & $\xi\ll1$ & $\xi\gg1$\\
\colrule
Single site
& $D_1^{\rm anom}$
& $\gamma^{5/2}t^{1/2}$
& $\gamma^3L$\\
($M=1$)
& $V_1^{\rm anom}$
& $\gamma^{5/2}t^{3/2}$
& $\gamma^3Lt$\\[4pt]
Half chain
& $D_{L/2}^{\rm anom}$
& $\gamma^2Lt$
& $\gamma^3L^3$\\
($M=L/2$)
& $V_{L/2}^{\rm anom}$
& $\gamma^2Lt^2$
& $\gamma^3L^3t$\\
\botrule
\end{tabular*}
}
\label{tab_dynamic_asymptotic}
\end{table}

\subsubsection{Interacting fermions in the strong-measurement limit}

An important question concerning the universality of the dynamic scaling is whether it persists in the presence of interactions.
To address this question, Ref.~\refcite{Yamamoto26e} further considered the interacting fermion chain described by
\begin{align}
H={}
-\sum_{j=1}^{L}
\left(
c_{j+1}^\dagger c_j+c_j^\dagger c_{j+1}
\right)+
V_{\rm int}\sum_{j=1}^{L}n_jn_{j+1},
\label{eq_dynamic_Hint}
\end{align}
under the same local particle-number monitoring.
In the strong-measurement limit $\gamma\gg1$ with fixed interaction strength $V_{\rm int}$, the off-diagonal elements of the density matrix in the Fock basis rapidly decay.
Second-order perturbation theory yields an effective classical dynamics described by the symmetric simple exclusion process (SEP) with hopping rate $2/\gamma$, independent of the interaction strength to leading order.
The spatiotemporal density correlation function then obeys the discrete diffusion equation
\begin{align}
\frac{d}{dt}C_L(x,t)
\simeq
\frac{2}{\gamma}
\left[
C_L(x+1,t)
+
C_L(x-1,t)
-
2C_L(x,t)
\right].
\label{eq_dynamic_SEP_C}
\end{align}
Solving this equation and substituting the resulting correlation function into Eq.~\eqref{eq_dynamic_noise_C}, one obtains the anomalous contribution to the noise as
\begin{align}
D_M^{\rm anom}(L,t)
\simeq
\frac{\gamma^3}{16(L-1)}
\sum_{m=1}^{L-1}
\frac{
\sin^2(Mm\pi/L)
\left[
1-e^{-\frac{8t}{\gamma}\sin^2(m\pi/L)}
\right]
}{
\sin^4(m\pi/L)
}.
\label{eq_dynamic_noise_SEP}
\end{align}

Remarkably, in the scaling limit $L,t/\gamma\to\infty$ with fixed $t/(\gamma L^2)$, this expression reproduces not only the same scaling exponents but also exactly the same scaling functions in Eqs.~\eqref{eq_dynamic_fsingle} and \eqref{eq_dynamic_fhalf} as those obtained for free fermions at arbitrary finite measurement strengths.
The mapping onto the SEP also provides a physical interpretation of the characteristic time scale $\gamma L^2$.
The suppression of particle hopping by the quantum Zeno effect leads to a diffusion constant proportional to $\gamma^{-1}$, and hence the time required for particles to diffuse over a distance of order $L$ scales as $\gamma L^2$.
While the validity of the same scaling relations for interacting systems at finite measurement strengths remains an open question, these analytical results demonstrate that universal properties of monitored quantum many-body dynamics can be extracted directly from measurement records without postselection.

The connection between the statistics of measurement records and hydrodynamics has been recently investigated in Ref.~\refcite{Buchhold26}.
Using fluctuating hydrodynamics,\cite{Derrida07,Spohn14,Bertini15,Wienand24} the authors showed that the anomalous contribution to the variance of measurement records in a half chain scales as $L^{z+1}t$ in the long-time regime, where $z$ is the dynamic exponent characterizing the transport of a conserved charge in the monitored system.
This result is consistent with the exact scaling exponent $\alpha=3$ obtained above for diffusive systems with $z=2$ and suggests a broader connection between the statistics of measurement records and hydrodynamic universality.

\section{Waiting-time statistics in monitored quantum many-body systems}
\label{sec_wtd}
Among several statistical quantities that characterize measurement records, we next focus on waiting-time statistics as a representative probe of their temporal structure.
As introduced in Sec.~\ref{sec_basics}, the waiting-time distribution describes the probability distribution of the time interval between consecutive jump events, revealing trajectory-level dynamical information that is not directly accessible from the unconditional steady-state density matrix alone.
Waiting-time statistics have a long history, originating from studies of photon-counting records\cite{Carmichael89,Vyas88,Reynaud88,Cohen86,KimKnight89,Vyas89,Bardou94} and subsequently becoming an important tool in electronic systems and quantum transport.\cite{Albert11,Albert12,Thomas13,Delteil14,Dasenbrook14,Haack14,Dasenbrook15,Stegmann21,Schulz23}
Within Lindblad and related quantum jump descriptions of open systems, waiting-time distributions have also been extensively studied,\cite{Brandes08,Kosov16,Santos25} with applications ranging from feedback control\cite{Brandes16} and hitting statistics\cite{Chia17} to parameter estimation\cite{Radaelli24} and hidden-state detection.\cite{Sifft25}
Waiting-time statistics become particularly rich in many-body systems, as interactions and collective dynamics can generate temporal correlations that have no counterpart in single-particle settings.
We first review representative examples in which waiting-time statistics reveal such many-body dynamics, and then discuss more recent developments in continuously monitored systems, where anomalous waiting-time distributions can emerge even when the unconditional stationary state itself is featureless.

\subsection{Waiting-time statistics in Lindblad many-body dynamics}

\subsubsection{Electron transport through quantum dots}
We first review earlier studies of waiting-time statistics in mesoscopic conductors, where the focus is primarily on coherent internal dynamics and interaction effects, including strong correlations among a few electronic degrees of freedom.
An early example was provided by Rajabi et al.\cite{Rajabi13}, who studied subgap electron transport through a single-level quantum dot coupled to one normal and one superconducting lead.
In the large-gap limit, the dot is described by
\begin{align}
H
=
\epsilon\sum_{\sigma}d_\sigma^\dagger d_\sigma
+
U d_\uparrow^\dagger d_\uparrow d_\downarrow^\dagger d_\downarrow
-
\frac{\Gamma_S}{2}
\left(
d_\uparrow^\dagger d_\downarrow^\dagger
+
d_\downarrow d_\uparrow
\right),
\end{align}
where the last term stands for coherent Cooper-pair transfer between the dot and the superconducting lead.
Here, $\epsilon$ denotes the single-particle energy level of the dot, $U>0$ is the repulsive Coulomb interaction, and $\Gamma_S$ characterizes the coupling to the superconducting (S) lead.
In the unidirectional-transport regime, electrons are injected from the normal lead through the jump operators
\begin{align}
L_\sigma=\sqrt{\gamma_N}\,d_\sigma^\dagger .
\end{align}
Here, $\gamma_N$ denotes the electron injection rate from the normal (N) lead.
In the following, we focus on the weak-coupling regime $\gamma_N\ll\Gamma_S$.
Removing the jump terms associated with electron injection from the normal lead gives the no-jump superoperator
\begin{align}
\mathscr L_0(\rho)
=
-i[H,\rho]
-
\frac{\gamma_N}{2}
\sum_\sigma
\left\{
d_\sigma d_\sigma^\dagger,\rho
\right\},
\end{align}
where we note that Ref.~\refcite{Rajabi13} formulates the problem using a tilted Liouvillian.
During this no-jump evolution, the superconducting pairing term induces coherent oscillations between the empty and doubly occupied states. The characteristic oscillation frequency is, to zeroth order in $\gamma_N$, given by the splitting between the Andreev bound states,
\begin{align}
2\epsilon_A=\sqrt{\delta^2+\Gamma_S^2},
\qquad
\delta=2\epsilon+U.
\end{align}
In particular, at resonance, $\delta=0$, the waiting-time distribution after a jump into the doubly occupied state is approximately given by
\begin{align}
W_{e\to o}(\tau)
\simeq
\gamma_N e^{-\gamma_N\tau}
\left[
1-\cos(\Gamma_S\tau)
\right].
\end{align}
Here, the subscript $e$($o$) denotes a jump from the odd-(even-) to the even-(odd-) occupation sector.
Since $2\epsilon_A=\Gamma_S$ at resonance, the oscillatory factor in the waiting-time distribution directly encodes the Andreev bound state splitting. The oscillations therefore provide a direct signature of coherent Cooper-pair transfer between the quantum dot and the superconducting lead.

Related studies further demonstrated that waiting-time statistics can reveal
dynamical information about quantum dots and other mesoscopic conductors beyond the average current.
Thomas and Flindt\cite{Thomas14} studied waiting-time statistics of noninteracting fermions transported through a central scattering region between two leads using a tight-binding description.
For a quantum point contact, they found a crossover of the waiting-time distribution from Wigner--Dyson statistics in the perfect-transmission limit to Poissonian statistics in the low-transmission limit.\cite{Albert12} For quantum-dot structures, coherent internal dynamics instead gives rise to oscillations in the waiting-time distribution,
whose characteristic frequencies reflect the relevant energy scales.
Although their main calculations are based on coherent tight-binding dynamics, they also showed that the waiting-time distribution for a single-level quantum dot can be formulated within a Markovian generalized master equation, which is closely related to a Lindblad description.
Ptaszy\'nski\cite{Ptaszynski17} considered electron transport through a double quantum dot coupled to spin-polarized leads. 
The waiting-time distribution exhibits a nontrivial dependence on the exchange coupling between the dots and the magnetic field gradient, thereby revealing oscillations between the spin states of the molecule. 
Notably, the exact identities that relate the cumulants of the waiting-time distribution to those of the full counting statistics for renewal
processes\cite{Albert11} break down because the exchange interaction between the two dot spins generates pronounced correlations between successive waiting times.
More recently, Kleinherbers et al.\cite{Klein21} studied two double quantum dots
coupled through the Coulomb interaction. 
The coupled system supports several coherent charge-oscillation modes, and an appropriate choice of the bias voltage can selectively preserve a mode in which the charge oscillations of the two double
quantum dots are synchronized in antiphase.
They showed that the common oscillation frequency can be detected through the waiting-time distributions, while the antiphase locking is revealed by the second-order coherence function between tunneling events in the two double quantum dots.

\subsubsection{Particle transport in noninteracting quantum chains}
Landi\cite{Landi21} studied waiting-time statistics in boundary-driven noninteracting fermion chains coupled to Lindblad reservoirs at the two edges. Exploiting the quadratic structure of the dynamics, the waiting-time distributions can be expressed in terms of single-particle matrices, allowing large system sizes to be analyzed without directly treating the exponentially growing many-particle Hilbert space. As a representative example, Landi considered a tight-binding chain with on-site potential described by
\begin{align}
H
=
-J\sum_{j=1}^{L-1}
\left(
c_j^\dagger c_{j+1}
+c_{j+1}^\dagger c_j
\right)
-V\sum_{j=1}^{L}c_j^\dagger c_j.
\label{eq_wtd_tb}
\end{align}
In a unidirectional transport setup, particles are injected at the left edge and extracted at the right edge, corresponding to the jump operators
\begin{align}
L_{1,+}=\sqrt{\gamma}\,c_1^\dagger,
\qquad
L_{L,-}=\sqrt{\gamma}\,c_L .
\end{align}
Since both jump channels are perfectly monitored, the no-jump superoperator introduced in Sec.~\ref{sec_current} takes the form
\begin{align}
\mathscr L_0(\rho)
=
-i[H,\rho]
-\frac{\gamma}{2}
\left\{
c_1c_1^\dagger+c_L^\dagger c_L,\rho
\right\}.
\label{eq_wtd_landi_L0}
\end{align}
For an initially empty chain, the waiting-time distribution between a particle injection at the left edge and the next extraction event at the right edge exhibits a characteristic sequence of peaks, reflecting coherent propagation through the chain. 
In particular, the position of the first peak scales linearly with the system size, $t_{\rm peak}\propto L$, reflecting ballistic transport. In contrast, the waiting-time distribution between consecutive injection events at the same edge becomes essentially independent of the system size for sufficiently large chains, indicating that it mainly probes the local system--reservoir dynamics.

Coppola et al.\cite{Coppola24} further generalized this framework to Gaussian-preserving Lindblad dynamics with imperfect monitoring, including both fermionic and bosonic systems as well as particle-nonconserving quadratic Hamiltonians with pairing terms. 
In particular, they showed that the conditional dynamics generated by $\mathscr L_0$, including undetected jump processes, is governed by a closed nonlinear Riccati-type equation for the correlation matrix.
As a representative example, they considered the tight-binding Hamiltonian in Eq.~\eqref{eq_wtd_tb} with $V=0$. The corresponding superoperator $\mathscr L_0$ is given by
\begin{align}
\mathscr L_0(\rho)
=
-i[H,\rho]
-\frac{\gamma}{2}
\{c_1c_1^\dagger,\rho\}
+
\gamma\sum_{j=2}^{L}
\left[
(1-\Lambda_-)c_j\rho c_j^\dagger
-\frac{1}{2}\{c_j^\dagger c_j,\rho\}
\right],
\label{eq_wtd_coppola_L0}
\end{align}
where particles are injected at site $1$ with perfect detection efficiency, while particles are lost from sites $j=2,\ldots,L$ with a finite detection efficiency $\Lambda_-$.
Coppola et al. studied the waiting-time distribution between consecutive injection events at site $1$, which vanishes at zero waiting time as a consequence of the Pauli exclusion principle. At short times, the distribution is almost independent of $\Lambda_-$ because the injected particle has not yet reached the lossy sites. At longer times, increasing $\Lambda_-$ suppresses the tail of the waiting-time distribution, as loss events are more likely to be detected.

Going beyond waiting-time distributions, Landi\cite{Landi23} investigated correlations in the sequence of jump events by recording which jump channel occurs at each event, irrespective of the time intervals between successive jumps. 
For a boundary-driven XY chain, these jump-channel sequences exhibit nontrivial correlations and recurring patterns whose structure changes qualitatively with system size, while U(1)-breaking pairing terms can destroy such patterns.
This demonstrates that quantum jump records contain information not only in the time intervals between events but also in the ordering of the jump channels.

\subsubsection{Waiting-time statistics and measurement-induced phenomena}
While the studies discussed above primarily focused on extracting information about particle transport from quantum jump records, more recent studies have explored the relationship between waiting-time statistics and the conditional dynamics of monitored many-body systems, particularly in connection with measurement-induced phenomena including entanglement dynamics.
Di Fresco et al.\cite{Fresco24} considered a free-fermion chain in which the particle density at a single site $j_0$ is continuously monitored through
\begin{align}
L_{j_0}=\sqrt{\gamma}\,n_{j_0}.
\end{align}
Note that the corresponding no-jump superoperator is given by
\begin{align}
\mathscr L_0(\rho)
=
-i\left(
H_{\rm eff}\rho-\rho H_{\rm eff}^\dagger
\right),
\end{align}
where
\begin{align}
H_{\rm eff}
=
H-\frac{i\gamma}{2}n_{j_0}, 
\end{align}
is the non-Hermitian Hamiltonian.
They found a strongly non-Poissonian waiting-time distribution with two distinct time scales: most jumps occur in close succession, producing a short-time exponential decay, while long dark intervals without detected jumps give rise to a pronounced long-time tail.
During these dark intervals, the dynamics is governed by $H_{\rm eff}$, and such intervals play a key role in generating the volume-law entanglement observed under local monitoring.
Increasing the number of monitored sites instead drives the system toward the Zeno regime with area-law entanglement.

Soares et al.\cite{Soares25} considered a Kitaev chain with a chemical potential term,
\begin{align}
H
=
-\sum_{j=1}^{L-1}
\left[
J c_j^\dagger c_{j+1}
+\eta c_j^\dagger c_{j+1}^\dagger
+\mathrm{H.c.}
\right]
+h\sum_{j=1}^{L}c_j^\dagger c_j ,
\end{align}
subject to local particle losses of fermions,
\begin{align}
L_j=\sqrt{2\gamma}\,c_j .
\end{align}
For $\eta=0$, all quantum trajectories eventually approach the vacuum, and the waiting-time distribution of successive loss events can be obtained exactly.
For a fixed $N$-particle sector, the waiting-time distribution for the time spent in this sector before the next particle-loss event is
\begin{align}
W(\tau|N)=2\gamma N e^{-2\gamma N\tau}.
\end{align}
With every trajectory starting from a fixed initial particle number $N_0$, each loss event reduces the particle number by one, so that every trajectory successively visits the sectors $N=N_0,N_0-1,\ldots,1$ exactly once before reaching the vacuum.
If we average equally over the $N_0$ waiting intervals associated with the successive particle-number sectors, the waiting-time distribution becomes
\begin{align}
W(\tau)
&=
\sum_{N=1}^{N_0}\frac{1}{N_0}W(\tau|N)
=
\frac{1}{N_0}
\sum_{N=1}^{N_0}
2\gamma N e^{-2\gamma N\tau}.
\end{align}
Consequently, the long-time behavior is dominated by the slowest-decaying contribution from the single-particle sector,
\begin{align}
W(\tau)
\simeq
\frac{2\gamma}{N_0}e^{-2\gamma\tau}
\qquad
(\tau\to\infty).
\end{align}
The exact waiting-time distribution thus directly reflects the successive depletion of particles along the loss trajectory.
For finite pairing $\eta\neq0$, this simple depletion picture no longer applies, since pairing competes with particle loss and gives rise to finite-density entangled steady-state trajectories.
In this regime, numerical finite-size scaling of the entanglement entropy reveals a measurement-induced entanglement transition from logarithmic to area-law scaling.\cite{Soares25}
We remark that a recent replica field-theory analysis of a related density-monitored Ising chain further showed that breaking $U(1)$ particle-number conservation through pairing changes the effective symmetry class and can stabilize an entangled phase at weak monitoring, in contrast to the asymptotic area-law behavior in the $U(1)$-symmetric limit.\cite{LeGal25Replica}

More broadly, Islam and Iemini\cite{Islam26} showed that initial-state inhomogeneity can be used to control waiting-time statistics in a collectively monitored spin system, thereby providing a possible route toward improving the experimental accessibility of measurement-induced phase transitions.
While the waiting time generically scales as $1/N$ with the total number of spins $N$, imposing a detector-resolution constraint, it is strongly enhanced as the relative angle between two spin ensembles is increased and remains finite in the anti-aligned limit.
This suggests that increasing the waiting time between successive jumps may improve the experimental ability to resolve individual quantum jumps, thereby facilitating the observation of the entanglement transitions, although the accompanying increase in the entanglement-saturation time can partially reintroduce the postselection barrier.

In a related experiment, Liu et al.\cite{Liu24} demonstrated the control of collective jump statistics in a microwave-driven dissipative Rydberg gas.
In the bistable regime, stochastic switching between metastable phases with low and high Rydberg densities was continuously monitored through the electromagnetically induced transparency detection method.
Without microwave driving, the waiting times are approximately exponentially distributed, whereas dual-tone microwave driving produces pronounced subharmonic peaks in the distribution.
Here, the observed ``collective jumps'' are not microscopic quantum jumps associated with individual Lindblad operators, but emergent switching events between metastable many-body states.
Their waiting-time statistics can therefore be viewed as a broader extension of the concept from microscopic quantum jumps to collective stochastic events.

Waiting-time statistics have also been investigated in the context of first-detection problems in stroboscopically monitored quantum many-body systems.\cite{Barkai25,Barkai25c,Gambassi25}
Recently, De Fazio et al.\cite{DeFazio26} obtained exact first-detection statistics for the return of a locally monitored subsystem to its initial state in the deterministic Floquet quantum East model by deriving a renewal equation relating the first-detection probability to the subsystem Loschmidt echo.
They showed that the first-detection statistics obey a geometric distribution when the interval between successive measurements is longer than or equal to the relaxation time of the subsystem, whereas shorter measurement intervals lead to correlations between measurement outcomes and hence deviations from geometric statistics.

\subsection{Anomalous long-time tails in waiting-time distributions}
We now turn to a qualitatively different role of waiting-time statistics, where restricting the detected quantum jumps to a subsystem reveals spatiotemporal correlations that are invisible in the waiting-time distribution of the whole system.
For the continuously monitored hard-core boson chain introduced in Eqs.~\eqref{eq_sfqj_H} and \eqref{eq_sfqj_jump}, Ref.~\refcite{Yamamoto26} investigated this problem by comparing waiting-time distributions of the whole system and a half-chain subsystem.
Identifying the jump channels with lattice sites in this model, we define the waiting-time distribution for jumps detected in a subsystem $A$ as
\begin{align}
W_A(\tau)
=
\sum_{i,j\in A}
W(\tau,j;i),
\label{eq_wtd_A}
\end{align}
where $W(\tau,j;i)$ is given by Eq.~\eqref{eq_WTDij} with $m=i$ and $n=j$ and satisfies the normalization condition in Eq.~\eqref{eq_WTDnorm}.

\begin{figure}[tb]
\centerline{\psfig{file=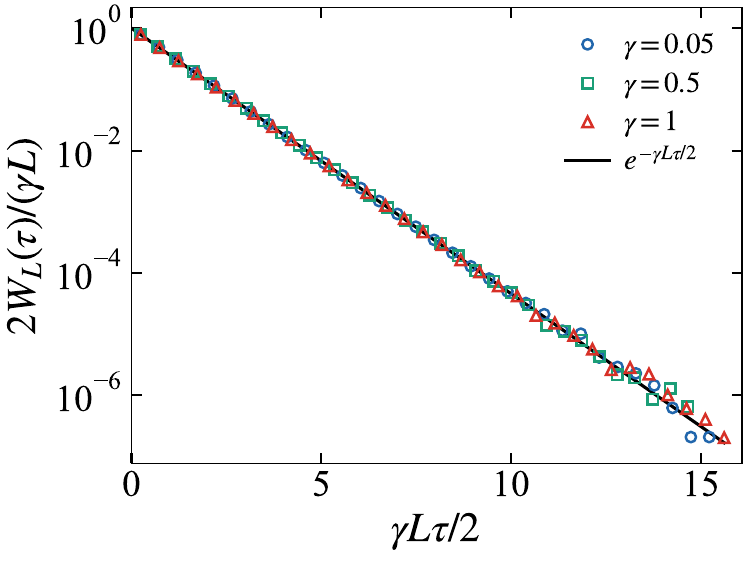,width=5in}}
\vspace*{8pt}
\caption{
Rescaled waiting-time distributions for the whole system in the continuously monitored Heisenberg model with $L=8$ at $\gamma=0.05$, $0.5$, and $1$.
The symbols represent the heights of the rescaled histograms with 32 bins, plotted at the centers of the respective bins.
The black solid line represents the analytical exponential distribution in Eq.~\eqref{eq_wtd_whole} after rescaling.
In the quantum trajectory simulations, the system is evolved from $t=-200$ to $t=0$ so that the ensemble-averaged density matrix at $t=0$ is well approximated by $\rho_{\rm ss}$.
The waiting-time distributions are obtained from $10^7$ trajectories.
}
\label{fig_wtd_whole}
\end{figure}

A useful starting point is the waiting-time distribution of the whole system.
Since particle-number conservation fixes the total jump rate along every trajectory, the waiting time between consecutive jumps in the whole system follows exactly the exponential distribution\cite{Le24}
\begin{align}
W_L(\tau)
=
\frac{\gamma L}{2}
\exp\left(
-\frac{\gamma L}{2}\tau
\right).
\label{eq_wtd_whole}
\end{align}
Thus, the jump process of the whole system is Poissonian irrespective of the interaction strength or the measurement strength, as long as the total particle number is conserved.
This exact Poissonian form is confirmed numerically by quantum-trajectory simulations, as shown in Fig.~\ref{fig_wtd_whole}.
For all measurement strengths displayed, the numerical histograms agree well with the analytical prediction in Eq.~\eqref{eq_wtd_whole}, showing that the waiting-time distribution of the whole system is indeed featureless.
The absence of nontrivial structure in Eq.~\eqref{eq_wtd_whole} naturally raises the question of whether waiting-time statistics can nevertheless retain many-body information when the detected jumps are spatially resolved.

\begin{figure}[tb]
\centerline{\psfig{file=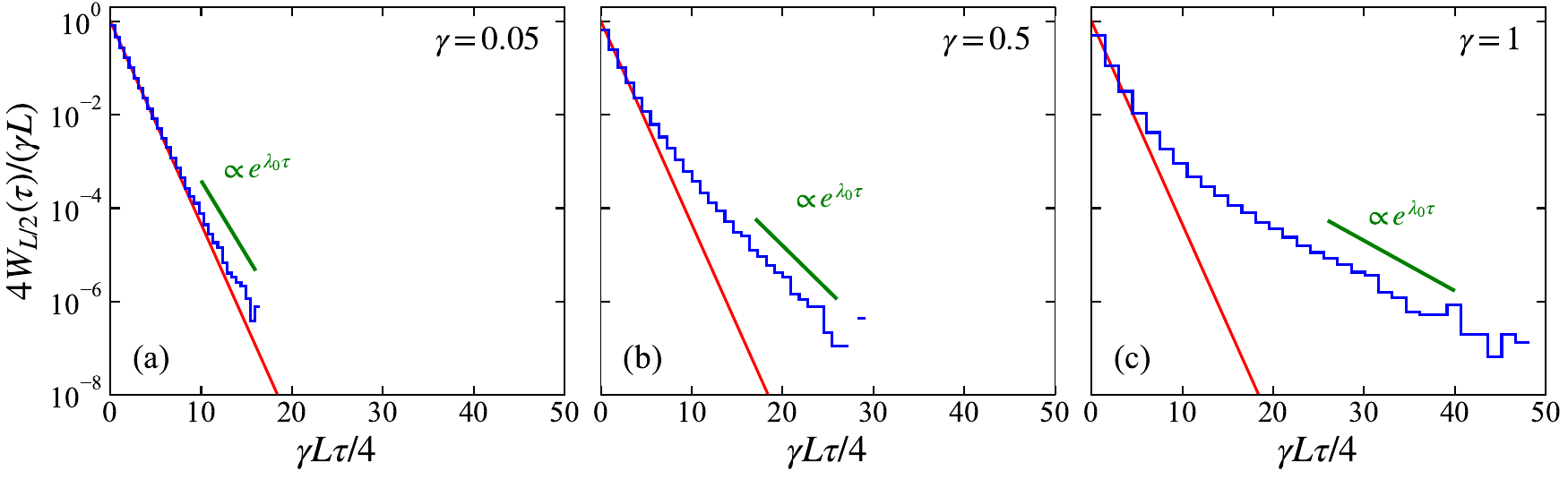,width=5in}}
\vspace*{8pt}
\caption{
Rescaled waiting-time distributions for the half-chain subsystem in the continuously monitored Heisenberg model with $L=8$ at (a) $\gamma=0.05$, (b) $\gamma=0.5$, and (c) $\gamma=1$.
The blue histograms represent the numerical waiting-time distributions after rescaling.
The red solid lines denote the Poissonian reference distribution, which reduces to the same exponential function $\exp(-\gamma L\tau/4)$ for all measurement strengths in the rescaled coordinates.
The green solid lines indicate the asymptotic exponential decay $\propto \exp(\lambda_0\tau)$ determined by the leading eigenvalue $\lambda_0$ of $\mathscr L_0$.
In the quantum trajectory simulations, the system is evolved from $t=-200$ to $t=0$ so that the ensemble-averaged density matrix at $t=0$ is well approximated by $\rho_{\rm ss}$.
The waiting-time distributions are obtained from $10^7$ trajectories.
The statistical fluctuations and missing histogram bins at long waiting times originate from the finite number of sampled trajectories.
}
\label{fig_wtd_anomalous}
\end{figure}

To address this question, we restrict the detected jumps to the half-chain subsystem $A=\{1,\ldots,L/2\}$.
Numerical results for the half-chain waiting-time distribution $W_{L/2}(\tau)$ obtained from quantum trajectory simulations are shown in Fig.~\ref{fig_wtd_anomalous}.\cite{Yamamoto26}
Remarkably, for all measurement strengths displayed, the half-chain waiting-time distribution initially exhibits a decay rate close to that of the Poissonian waiting-time distribution but develops a substantially heavier exponential tail at longer waiting times, even though the unconditional steady state remains the maximally mixed state.
Moreover, the deviation from the Poissonian waiting-time distribution becomes more pronounced as the measurement strength is increased.
This demonstrates that restricting the measurement record to a subsystem can expose dynamical correlations that are absent from both the unconditional steady state and the whole-system waiting-time statistics.

The origin of this anomalous tail can be understood from the spectrum of the conditional superoperator $\mathscr L_0$ introduced in Eq.~\eqref{eq_nojump}.
For the half-chain subsystem, Eq.~\eqref{eq_wtd_A} can be written in terms of the jump superoperator defined in Eq.~\eqref{eq_jump_superoperator} as
\begin{align}
W_{L/2}(\tau)
=
\int_0^\infty dt\,
\mathrm{Tr}
\left[
\mathscr J_{L/2}
e^{\mathscr L_0\tau}
\mathscr J_{L/2}
e^{\mathscr L_0t}
\rho_{\rm ss}
\right],
\label{eq_wtd_half}
\end{align}
where we used Eq.~\eqref{eq_WTDij}.
The mathematical properties of $\mathscr L_0$, including its spectral decomposition and complete positivity of $e^{\mathscr L_0t}$, are summarized in Appendix~\ref{app_L0}.
Assuming that $\mathscr L_0$ is diagonalizable, Eq.~\eqref{eq_wtd_half} can be expressed as a sum of exponentially decaying eigenmodes,
\begin{align}
W_{L/2}(\tau)
=
\sum_\alpha
C_\alpha e^{\lambda_\alpha\tau},
\label{eq_wtd_spectral}
\end{align}
where $\lambda_\alpha$ denotes an eigenvalue of $\mathscr L_0$ and $C_\alpha$ is the corresponding spectral weight.
We denote by $\lambda_0$ the eigenvalue with the largest real part.
Under the conditions discussed in Appendix~\ref{app_L0}, $\lambda_0$ is real and negative, so that the long-time behavior is governed by
\begin{align}
W_{L/2}(\tau)
\sim
C_0 e^{\lambda_0\tau}
\qquad
(\tau\rightarrow\infty).
\label{eq_wtd_longtime}
\end{align}
Importantly, $\lambda_0$ should not be confused with the spectral gap of the full trace-preserving Liouvillian\cite{Mori23gap,Mori20,Haga21}.
Rather than describing relaxation toward the unconditional steady state, $\lambda_0$ characterizes the long-time conditional dynamics under the constraint that no jump is detected in the selected set of monitoring channels.

\begin{figure}[tb]
\centerline{\psfig{file=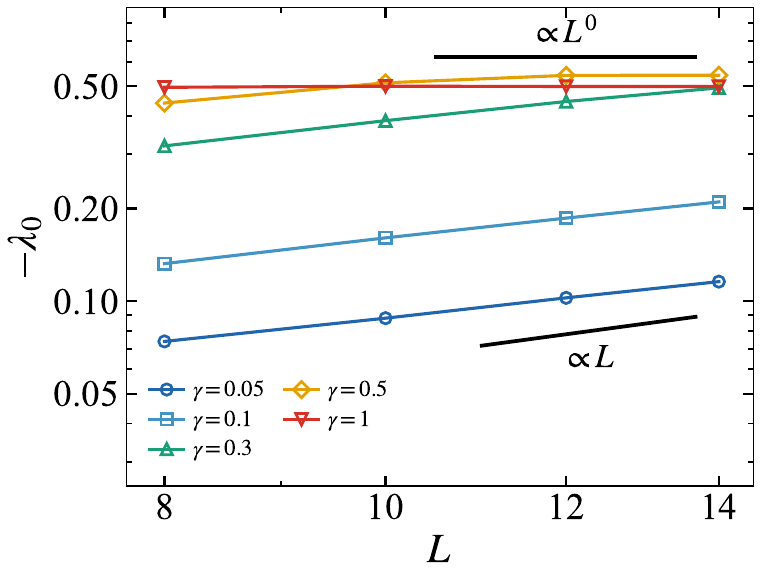,width=5in}}
\vspace*{8pt}
\caption{
System-size dependence of the magnitude of the leading eigenvalue $\lambda_0$ of $\mathscr L_0$ for different measurement strengths $\gamma$.
For weak measurement, $-\lambda_0$ increases approximately linearly with $L$, whereas for strong measurement it becomes nearly independent of the system size.
The black solid lines indicate the scaling behaviors $\propto L$ and $\propto L^0$ as guides to the eye.
}
\label{fig_wtd_nojumpop}
\end{figure}

Figure~\ref{fig_wtd_nojumpop} shows the system-size dependence of the leading eigenvalue $\lambda_0$.
Importantly, the system-size dependence of $\lambda_0$ changes qualitatively as the measurement strength is increased.
For weak measurement, the magnitude of $\lambda_0$ grows approximately linearly with system size, whereas for sufficiently strong measurement it becomes essentially independent of $L$.
Combining this fact with Eq.~\eqref{eq_wtd_longtime}, the asymptotic half-chain waiting-time distribution therefore behaves as
\begin{align}
W_{L/2}(\tau)
\sim
\begin{cases}
e^{-\mathcal O(L)\tau}, & \gamma\ll1,
\\
e^{-\mathcal O(1)\tau}, & \gamma=\mathcal O(1).
\end{cases}
\label{eq_wtd_scaling}
\end{align}
In the strong-measurement regime, the decay timescale remains finite as $L$ increases, indicating that the anomalous long-time tail persists in the thermodynamic limit.


The spectral analysis explains the anomalous behavior of the half-chain waiting-time distribution observed in Fig.~\ref{fig_wtd_anomalous}.
The asymptotic exponential slope agrees with $\lambda_0$, while the time window over which the $\lambda_0$ mode dominates systematically broadens as the measurement strength is increased.
We also note that the numerical data for the rescaled half-chain waiting-time distribution in Fig.~\ref{fig_wtd_anomalous} extend to larger values of $\gamma L\tau/4$ as the measurement strength $\gamma$ is increased, whereas those for the rescaled whole-system waiting-time distribution in Fig.~\ref{fig_wtd_whole} terminate at comparable values of $\gamma L\tau/2$.
This difference reflects the decrease in the rescaled asymptotic decay rate $-4\lambda_0/(\gamma L)$ for the half chain with increasing $\gamma$, in contrast to the whole system.

From an experimental perspective, the onset of the anomalous tail need not require sampling the extremely rare events at the deepest part of the distribution.
For example, at $\gamma=1$ in Fig.~\ref{fig_wtd_anomalous}(c), the half-chain WTD begins to deviate visibly from the Poissonian reference around $W_{L/2}(\tau)\sim\mathcal O(10^{-2})$.
This suggests that the onset of the anomalous behavior may already be accessible with approximately $10^2$--$10^3$ trajectory samples.\cite{Yamamoto26}
Since $W_{L/2}(\tau)$ is constructed solely from the occurrence times and positions of detected quantum jumps, no postselection of the many-body state is required.
Waiting-time statistics in a selected set of monitoring channels therefore provide a postselection-free probe of measurement-induced many-body effects even when the unconditional steady state and the whole-system waiting-time distribution are both featureless.

\section{Conclusions and Outlook}
\label{sec_outlook}
In this review, we have surveyed how the statistics of measurement records provide insights into monitored quantum many-body dynamics, ranging from transport and dynamical phase transitions to anomalous fluctuations and waiting-time distributions.
In particular, the statistics of measurement records in many-body systems reveal rich measurement-induced phenomena even when the unconditional steady state is featureless.
The central message of this review is that these quantities can be directly extracted from measurement records without requiring postselection of quantum trajectories.
Unlike approaches that characterize measurement-induced dynamics through probes of conditional many-body states, this approach does not require reconstructing such states or preparing multiple copies associated with the same measurement outcomes.
The statistics of measurement records provide a route to directly extracting the relevant dynamical observables from the records themselves.

These features make the statistics of measurement records experimentally friendly observables in monitored quantum many-body systems.
In ultracold atoms, local particle-loss protocols and off-resonant probe light, combined with quantum-gas microscopy, provide possible ingredients for spatially resolved monitoring.\cite{Ott13,Ashida16,Bakr09,Sherson10,Patil15,Luschen17}
An important experimental step is to obtain time-resolved records of individual detection events, going beyond the spatial information available from conventional microscopy snapshots.
Rydberg-atom arrays offer another promising platform, where programmable interactions and site-resolved mid-circuit measurements of ancillary atoms could provide access to spatiotemporal measurement records.\cite{Cech25,Cech26}
Related experiments in dissipative Rydberg gases have already demonstrated the detection of collective switching events through their waiting-time statistics.\cite{Liu24}
Superconducting quantum circuits and trapped-ion quantum processors are also promising platforms, where mid-circuit measurements and ancillary-qubit readout enable the acquisition of measurement records during many-body evolution.\cite{Koh22,Agrawal24,Cech27}

Several theoretical and experimental challenges remain.
An important question concerns the universality of the statistics of measurement records in monitored many-body systems.
Although recent studies have revealed nontrivial system-size dependence and dynamic scaling of jump-number fluctuations, it remains unclear to what extent the associated scaling exponents and scaling functions are universal across different many-body models and monitoring protocols.\cite{Yamamoto25,Yamamoto26e}
In this context, recent developments in hydrodynamic approaches to monitored many-body dynamics,\cite{Fava24,Gopalakrishnan26} including their application to the statistics of measurement records,\cite{Buchhold26} open up promising directions for future research.
It would be particularly interesting to clarify to what extent the statistical properties of measurement records can be understood in terms of the underlying hydrodynamics and whether they exhibit phenomena unique to monitored quantum many-body systems that go beyond a hydrodynamic description.
Extending these investigations to disordered and quasiperiodic systems,\cite{Matsubara25,Matsubara26} as well as to a broader class of nonreciprocal open quantum systems,\cite{Metelmann15,Metelmann17,Keck18,Yamamoto20,Hamanaka23,Wang23nonreciprocal,Begg24,Brighi24,Nadolny25,Belyansky25,Borchia26,Brighi26,Soares26} may reveal further classes of measurement-induced dynamical universality.
Experimentally, it will be important to assess the robustness of anomalous scaling against imperfect detection\cite{Coppola24} and limited spatiotemporal resolution, as well as the number of measurement records required to resolve it reliably.

Another important direction is to clarify the relation between the statistics of measurement records and other phenomena in monitored and open quantum many-body systems.
These include measurement-induced phase transitions in entanglement and observable sharpening,\cite{Skinner19,Agrawal24} dissipative phase transitions,\cite{Minganti18} and dynamical phase transitions in trajectory ensembles.\cite{Garrahan10}
Since these phenomena are characterized by different aspects of quantum dynamics, understanding when they lead to common signatures in jump statistics remains an open problem.
A related direction has recently been explored in Ref.~\refcite{Iadecola26}, where the temporal memory of local measurement records and its connection to the learnability of a conserved charge were investigated in the SEP, with implications for monitored quantum circuits with $U(1)$ symmetry.
It would also be interesting to investigate whether the spatiotemporal correlations encoded in measurement records can reveal information about operator spreading and many-body information propagation, complementing conventional correlation functions.\cite{Bohrdt17}
For waiting-time distributions, further understanding of the spectral properties of the superoperator $\mathscr L_0$,\cite{Yamamoto26} including the role of subleading eigenvalues and possible exceptional points,\cite{Minganti19,Minganti20} may help establish more general connections between the statistics of measurement records and nonequilibrium critical phenomena.

Finally, the development of efficient theoretical and computational frameworks for analyzing large-scale spatiotemporal measurement records is an important future direction.
Tensor-network approaches to tilted quantum channels already provide powerful tools for accessing trajectory ensembles and their dynamical phase structure.\cite{Cea26}
Beyond discrete measurement records, it is also interesting to explore the information encoded in the emitted radiation itself, whose temporal quantum correlations can provide additional insights into open-system dynamics and quantum metrology.\cite{Midha25}
Taken together, these developments suggest that the statistics of measurement records may provide a common framework connecting nonequilibrium statistical mechanics, quantum measurement theory, quantum information, and many-body dynamics, while offering a route toward experimental probes of measurement-induced phenomena without postselection.


\section*{Acknowledgements}
This work was partly supported by JSPS Program for Forming Japan's Peak Research Universities (J-PEAKS) Grant No.~JPJS00420230008,
JST ERATO Grant No.~JPMJER2302,
JSPS KAKENHI Grants No.~JP25K17327 and No.~JP24K16982, Fujikura Foundation,
Toyota Riken Scholar Program, Support Center for Advanced Telecommunications Technology Research, Matsuo Foundation, and Mazda Foundation.

\appendix{Properties of the conditional superoperator $\mathscr L_0$}
\refstepcounter{appref}
\label{app_L0}
In this appendix, we summarize several mathematical properties of the conditional superoperator $\mathscr L_0$ introduced in Eq.~\eqref{eq_nojump}.
These properties are useful for understanding why the long-time tail of the subsystem waiting-time distribution is controlled by a single eigenvalue of $\mathscr L_0$.

We first show that the conditional evolution generated by $\mathscr L_0$ is completely positive.
We decompose $\mathscr L_0$ as
\begin{align}
\mathscr L_0
=
\mathscr L_{\rm NH}
+
\mathscr L_{\rm J},
\end{align}
where
\begin{align}
\mathscr L_{\rm NH}(\rho)
&=
-i
\left(
H_{\rm eff}\rho-\rho H_{\rm eff}^\dagger
\right),
\\
\mathscr L_{\rm J}(\rho)
&=
\sum_{m\in\bar A}
L_m\rho L_m^\dagger.
\end{align}
The evolution generated by $\mathscr L_{\rm NH}$ takes the Kraus form
\begin{align}
e^{\mathscr L_{\rm NH}t}(\rho)
=
e^{-iH_{\rm eff}t}
\rho
e^{iH_{\rm eff}^\dagger t},
\end{align}
and is therefore completely positive.
The map $\mathscr L_{\rm J}$ is also completely positive, and consequently so is $e^{\mathscr L_{\rm J}t}$.
Using the Trotter product formula,
\begin{align}
e^{\mathscr L_0t}
=
\lim_{n\to\infty}
\left(
e^{\mathscr L_{\rm NH}t/n}
e^{\mathscr L_{\rm J}t/n}
\right)^n,
\end{align}
we conclude that $e^{\mathscr L_0t}$ is completely positive for $t\ge0$.

Unlike the full Liouvillian $\mathscr L$, the conditional superoperator $\mathscr L_0$ is not trace preserving.
For any physical density matrix $\rho\geq0$, the conditional evolution generated by $\mathscr L_0$ satisfies
\begin{align}
\frac{d}{dt}
\mathrm{Tr}
\left[
e^{\mathscr L_0t}\rho
\right]
=
-
\sum_{m\in A}
\mathrm{Tr}
\left[
L_m^\dagger L_m
e^{\mathscr L_0t}\rho
\right]
\le0.
\label{eq_app_trace}
\end{align}
Here, the inequality follows because the complete positivity of $e^{\mathscr L_0t}$ ensures that $e^{\mathscr L_0t}\rho$ remains positive semidefinite.
For a normalized initial state, $\mathrm{Tr}[e^{\mathscr L_0t}\rho]$ represents the probability that no quantum jump has been detected in the selected set of channels $A$ up to time $t$.
Equation~\eqref{eq_app_trace} therefore expresses the loss of this no-detection probability through quantum jumps occurring in $A$.

We introduce the right and left eigenmodes of $\mathscr L_0$ through
\begin{align}
\mathscr L_0(\rho_\alpha^R)
&=
\lambda_\alpha\rho_\alpha^R,
\\
\mathscr L_0^\dagger(\rho_\alpha^L)
&=
\lambda_\alpha^*\rho_\alpha^L,
\label{eq_app_eigen}
\end{align}
where the adjoint superoperator $\mathscr L_0^\dagger$ is defined through\cite{Breuer02} $\mathrm{Tr}[X\,\mathscr L_0(Y)]=\mathrm{Tr}[\mathscr L_0^\dagger(X)\,Y]$.
Using Eq.~\eqref{eq_nojump}, it is explicitly given by
\begin{align}
\mathscr L_0^\dagger(X)
=
\mathscr L^\dagger(X)
-
\sum_{m\in A}
L_m^\dagger X L_m.
\label{eq_app_L0adj}
\end{align}
Here, $\mathscr L^\dagger$ is the adjoint Liouvillian already used to generate Heisenberg picture dynamics in the main text.
Since $\mathscr L_0$ is Hermiticity preserving, i.e.,
$\mathscr L_0(X^\dagger)=[\mathscr L_0(X)]^\dagger$,
an eigenvalue $\lambda_\alpha$ is accompanied by its complex conjugate $\lambda_\alpha^*$.
Hence, the eigenvalues of $\mathscr L_0$ are either real or appear in complex conjugate pairs.

For completeness, we introduce the vectorized representation $|X)$ of an operator $X$,\cite{Yamamoto26,Jamiolkowski72,Choi75,Yoshioka19,Shibata19,Yamamoto21} adopting the convention
\begin{align}
|\psi\rangle\langle\phi|
\mapsto
|\psi\rangle\otimes\langle\phi|^{\rm T},
\end{align}
where ${\rm T}$ denotes the transpose in the chosen basis.
In this representation, the conditional superoperator becomes
\begin{align}
\mathcal L_0
=
\mathcal L
-
\sum_{m\in A}
L_m\otimes L_m^*,
\label{eq_app_L0vec}
\end{align}
where $\mathcal L$ denotes the vectorized representation of the full Liouvillian.
The adjoint superoperator $\mathscr L_0^\dagger$ is represented by the Hermitian conjugate matrix $\mathcal L_0^\dagger$.
Accordingly, the eigenvalue equations become
\begin{align}
\mathcal L_0|\rho_\alpha^R)
&=
\lambda_\alpha|\rho_\alpha^R),
\\
\mathcal L_0^\dagger|\rho_\alpha^L)
&=
\lambda_\alpha^*|\rho_\alpha^L).
\label{eq_app_eigen_vec}
\end{align}
Assuming that $\mathcal L_0$ is diagonalizable, the left and right eigenmodes can be normalized according to the biorthogonality relation
\begin{align}
(\rho_\alpha^L|\rho_\beta^R)
=
\delta_{\alpha\beta}.
\label{eq_app_biorth}
\end{align}
This yields the spectral decomposition
\begin{align}
\mathcal L_0
=
\sum_\alpha
\lambda_\alpha
|\rho_\alpha^R)
(\rho_\alpha^L|,
\label{eq_app_spectral}
\end{align}
and hence
\begin{align}
e^{\mathcal L_0t}
=
\sum_\alpha
e^{\lambda_\alpha t}
|\rho_\alpha^R)
(\rho_\alpha^L|.
\label{eq_app_propagator}
\end{align}
Equation~\eqref{eq_app_propagator} directly leads to the spectral representation of the waiting-time distribution in Eq.~\eqref{eq_wtd_spectral}.

We next discuss the eigenvalue $\lambda_0$ with the largest real part.
We assume that this eigenvalue is nondegenerate and unique with respect to the real part.
Provided that the initial state has a nonzero overlap with the corresponding leading left eigenmode, the normalized long-time conditional state approaches the normalized leading right eigenmode as
\begin{align}
\lim_{t\to\infty}
\frac{
e^{\mathscr L_0t}\rho(0)
}{
\mathrm{Tr}
[
e^{\mathscr L_0t}\rho(0)
]
}
=
\frac{\rho_0^R}{\mathrm{Tr}[\rho_0^R]}.
\label{eq_app_quasisteady}
\end{align}
Since $e^{\mathscr L_0t}$ is completely positive, Eq.~\eqref{eq_app_quasisteady} is positive semidefinite.
Taking the trace of the eigenvalue equation $\mathscr L_0(\rho_0^R)=\lambda_0\rho_0^R$ gives
\begin{align}
\lambda_0
\mathrm{Tr}
\left[
\rho_0^R
\right]
=
-
\sum_{m\in A}
\mathrm{Tr}
\left[
L_m^\dagger L_m\rho_0^R
\right].
\label{eq_app_lambda0}
\end{align}
If the normalized leading right eigenmode has a nonzero jump rate in the selected set of channels $A$, the right-hand side of Eq.~\eqref{eq_app_lambda0} divided by $\mathrm{Tr}[\rho_0^R]$ is strictly negative, and we therefore obtain
\begin{align}
\lambda_0<0.
\end{align}
Thus, $\mathscr L_0$ generically has no zero eigenvalue corresponding to a stationary state.









\section*{References}









\bibliographystyle{unsrt}
\bibliography{refs}









\end{document}